%% file: main.tex
\documentclass[aps,prd,reprint,superscriptaddress,nofootinbib]{revtex4-2}
\usepackage{amsmath,amssymb}
\usepackage{graphicx}
\usepackage{array}
\usepackage[colorlinks=true,linkcolor=blue,citecolor=blue,urlcolor=blue]{hyperref}

\newcommand{\nuebar}{\bar\nu_e}
\newcommand{\swsq}{\sin^2\theta_W}
\newcommand{\fg}{f_\gamma}
\newcommand{\fbp}{f_{\beta^+}}
\newcommand{\mwe}{m.w.e.}

\begin{document}

\title{What would a measurement of the weak mixing angle with reactor antineutrino--electron scattering at shallow depth require?}

\author{Young Ju Ko}
\email{yjkophys@jejunu.ac.kr}
\affiliation{Department of Physics, Jeju National University, Jeju 63243, Republic of Korea}

\begin{abstract}
Reactor antineutrino--electron scattering measures the weak mixing angle at a momentum transfer of a few MeV, but in a detector tens of meters from a reactor core the backgrounds exceed the signal by orders of magnitude. Earlier studies projected sensitivities for an assumed background rejection; we instead determine the detector performance that a given precision requires. We consider a hydrogen-rich organic scintillator 24~m from a 2.8~GW$_{\rm th}$ core under about 20~m.w.e. An uncertainty of 0.006 on $\sin^2\theta_W$, the precision of all neutrino data combined, then requires, at 10~t$\cdot$yr, an electron selection that passes no more than a few times $10^{-4}$ of $\gamma$ rays. Under our background model, the same selection must reject positrons from cosmogenic $^{11}$C and from untagged inverse beta decay events more strongly than ortho-positronium tagging can. With a $\gamma$ selection at this limit, the background must also be as stable between reactor-on and reactor-off periods as the 0.4\% hardware stability demonstrated by TEXONO, and, for these requirements to hold, the calibrations of the signal and its normalization must be known to about 0.5\%. These requirements lie beyond any demonstrated detector; published simulations reach only the $\gamma$ requirement, at their edge.
\end{abstract}

\maketitle

\input{sections/intro}
\input{sections/model}
\input{sections/backgrounds}
\input{sections/statistics}
\input{sections/results}
\input{sections/discussion}
\input{sections/conclusions}

\begin{acknowledgments}
This work was supported by the National Research Foundation of Korea (NRF) grant funded by the Korea government (MSIT) (No.~RS-2026-25587387).
\end{acknowledgments}

\section*{AI Use Disclosure}
Besides the calculations described in Sec.~\ref{sec:stat}, AI tools were used as follows. Claude Opus 5.5 (Anthropic) assisted with literature searches, with checking quoted values against the original sources, and with drafting and editing the text. Gemini 4 (Google), including its Deep Research mode, was used for a preliminary literature survey and for a final review of the manuscript. Claude Fable 5.2 (Anthropic) and ChatGPT Sol 6.2 (OpenAI) were used for simulated peer review and for checking the internal consistency of the numbers. The author set the scope, the models, and the conclusions, checked every quoted value against its original source, decided which suggestions to adopt, and takes full responsibility for the content.

\appendix
\input{sections/appendix}

\bibliography{refs}

\end{document}

%% file: sections/intro.tex
\section{Introduction}
\label{sec:intro}

The weak mixing angle $\swsq$ is known precisely at the $Z$ pole. At low momentum transfer, one of the most precise determinations comes from atomic parity violation (APV) in cesium, $\swsq = 0.2348 \pm 0.0022$ at $Q \approx 2.4$~MeV~\cite{AtzoriCorona:2026}, and parity-violating electron scattering adds points near $Q \approx 160$~MeV~\cite{Qweak:2018,E158:2005}. Neutrino scattering gives determinations that do not depend on atomic-structure calculations. Among them, accelerator $\nu_\mu$--$e$ scattering at $Q \approx 140$~MeV is the most precise single input (CHARM-II, $0.232 \pm 0.008$)~\cite{CHARMII:1993,CHARMII:1994,CHARMII:1995,AtzoriCorona:2026}, and the combined neutrino data yield $0.232 \pm 0.006$~\cite{AtzoriCorona:2026}. Reactor antineutrino--electron scattering at recoil energies $T$ of 1--8~MeV probes momentum transfers $Q = (2m_eT)^{1/2}$ of about 1--3~MeV, the momentum-transfer scale of APV~\cite{AtzoriCorona:2026}. Its present precision is modest. It was first observed with a plastic scintillator at the Savannah River reactor~\cite{Reines:1976} and later measured at the Krasnoyarsk, Rovno, and Bugey reactors, mainly in searches for a neutrino magnetic moment~\cite{Vidyakin:1992,Derbin:1993,MUNU:2005}. TEXONO measured it with CsI(Tl) at recoil energies above 3~MeV ($Q \approx 2$--3~MeV), above the strongest natural $\gamma$ line (2.615~MeV)~\cite{TEXONO:2010}, and the result corresponds to $0.274^{+0.042}_{-0.040}$, about 15\%, in the reanalysis of Ref.~\cite{AtzoriCorona:2026}. Reactor coherent elastic neutrino--nucleus scattering (CE$\nu$NS) already gives $0.228^{+0.022}_{-0.020}$ from CONUS+ Run~1 and Run~2 data in the same reanalysis~\cite{CONUSplus:2025,CONUSplus:2026,AtzoriCorona:2026}, but it probes the nuclear weak charge and carries nuclear form-factor and quenching systematics. $\nuebar$--$e$ scattering involves only leptonic couplings, so the two channels do not substitute for each other. This combination of a low momentum transfer with purely leptonic couplings has renewed interest in reactor $\nuebar$--$e$ scattering despite its modest present precision.

Recent sensitivity studies for detectors within about 50~m of a reactor core project a relative uncertainty on $\swsq$ of about 10\%. Delgadillo \emph{et al.}~\cite{Delgadillo:2026} obtain 8\%, 11\%, and 20\% (1$\sigma$) for CLOUD-, TAO-, and DANSS-like configurations. For CLOUD, a detector of up to 10~t about 35~m from a core at Chooz, they assume that the LiquidO technology~\cite{LiquidO:2021} reduces the backgrounds to the level of a site under 300~\mwe\ of overburden. The CLOUD site is at the surface with about 3~\mwe, and the experiment aims at a precision of 10\% or better~\cite{CLOUD:2025}. Cao \emph{et al.}~\cite{Cao:2026} obtain $0.239^{+0.037}_{-0.041}$ (90\% C.L.) for a 1-t TAO-like detector at 44~m, with bin-to-bin background shape uncertainties of 1.0\% (radioactive contaminants) and 1.5\% (muon-induced backgrounds) estimated from an assumed six-month reactor-off period.

In both studies the treatment of backgrounds sets the result. In Ref.~\cite{Delgadillo:2026}, most of the gain between the conservative and optimistic scenarios for the TAO- and DANSS-like configurations comes from reducing the background shape uncertainty from 1\% to 0.2\%, while the CLOUD case is limited by statistics under its 300-\mwe\ background assumption. Reference~\cite{Cao:2026} finds the sensitivity limited by backgrounds and energy nonlinearity and points to improved directional reconstruction and particle identification. In both, however, the background suppression of the detector enters as a fixed input, and how demanding that input is for a real detector is not addressed.

The demand follows from the low signal rate. $\nuebar$--$e$ scattering gives a single prompt signal, with no delayed coincidence to separate it from backgrounds. For recoil energies of 1--2~MeV at 24~m from a commercial core, the signal is about 0.19 events per kg, day, and MeV. A tonne-scale liquid scintillator detector at shallow depth records singles at about $2\times10^{3}$ in the same units~\cite{TAO:2026} (Sec.~\ref{sec:bkg}), four orders of magnitude higher and dominated by $\gamma$ rays from natural radioactivity. Among the positron backgrounds, which the electron selection must also reject, two dominate: inverse beta decay (IBD) positrons, which before neutron tagging amount to 3--119 times the signal depending on the energy interval, and the $\beta^+$ emitter $^{11}$C, produced by cosmic-ray muons on carbon, at 1--2~MeV.

For such a detector, about 24~m from a commercial reactor core under an overburden of about 20~\mwe, we ask what the detector must achieve to reach $\sigma(\swsq) = 0.024$, the level of the recent projections, and $\sigma(\swsq) = 0.006$, which would give reactor $\nuebar$--$e$ scattering the weight of all neutrino data combined. Requirement-type studies exist: Conrad, Link, and Shaevitz~\cite{Conrad:2005} derived purity and depth requirements, and the TEXONO proposal~\cite{TEXONO:2000} assumed a 1\% detector systematic uncertainty for its reactor on/off comparison. The particle discrimination required of present event-topology detectors, however, has not been quantified. An organic scintillator also records IBD in the same target, and, as in Conrad \emph{et al.}, the tagged IBD rate normalizes the antineutrino flux, so the electron-scattering measurement is largely independent of the flux model (Sec.~\ref{sec:res_exposure}). We describe the ability to select electrons by two free parameters: $\fg$, the fraction of $\gamma$ events that survive the electron selection, and $\fbp$, the same fraction for positrons. Backgrounds that survive the selection are subtracted using reactor-off data, so the background stability $\delta$, which the studies above found to drive the result, is the third parameter. Calibrations that enter the signal and its normalization, such as the neutron-tagging efficiency and the energy scale, add accuracy requirements (Sec.~\ref{sec:res_exposure}). The outcome is a map of the conditions needed for a given target rather than the sensitivity of a particular detector; published detector performance appears on the map only as ranges.

Section~\ref{sec:model} describes the signal and the detector model, Sec.~\ref{sec:bkg} the backgrounds, and Sec.~\ref{sec:stat} the statistical treatment. Section~\ref{sec:results} presents the requirements, Sec.~\ref{sec:disc} places them against present technology and earlier assumptions, and Sec.~\ref{sec:concl} concludes.

%% file: sections/model.tex
\section{Signal and detector model}
\label{sec:model}

\subsection{Site and detector}
\label{sec:site}

We assume a detector in the tendon gallery of a commercial pressurized-water reactor 23.7~m from the center of a core of 2.8~GW thermal power, as for the NEOS and NEON detectors, which ran in the tendon galleries of two reactors of the Hanbit complex~\cite{NEOS:2017,NEON:2025}. For the fission fractions we take the average effective values measured at the RENO near detector, which views the six reactors of the same complex: 0.573, 0.073, 0.299, and 0.055 for $^{235}$U, $^{238}$U, $^{239}$Pu, and $^{241}$Pu~\cite{RENO:2019}.

The minimum overburden, from the ground and building structures, is about 20~\mwe, and the measured muon flux is six times lower than at sea level~\cite{NEOS:2017,NEON:2023}. Cosmogenic rates follow the muon flux rather than the nominal depth. We take them from the 25~\mwe\ row of Table~VII of Conrad \emph{et al.}~\cite{Conrad:2005}, calculated for a flat overburden. Its muon flux, 88.3~m$^{-2}$\,s$^{-1}$, is about half the sea-level flux of about 1~cm$^{-2}$\,min$^{-1}$~\cite{PDG:2020} and about three times the flux at the site, so the cosmogenic backgrounds are taken on the high side (Sec.~\ref{sec:bkg}). Unless stated otherwise, all results use these cosmogenic rates; where the configuration has to be named, as in comparisons with 300~\mwe, we call it 25~m.w.e. We repeat the calculation at 300~\mwe, the minimum depth required by Conrad \emph{et al.} Earlier projections used the same depth as an effective overburden for the background rejection of LiquidO~\cite{Brdar:2024,Delgadillo:2026}. At both depths $\fg$ and $\fbp$ remain free parameters.

We take the target to be a hydrogen-rich organic scintillator and leave its mass open; results are given as a function of fiducial exposure in t$\cdot$yr. The medium enters through three quantities: $3.3\times10^{26}$ electrons per kg for the signal, as for linear alkylbenzene (LAB); $7.17\times10^{25}$ free protons per kg for IBD, from the hydrogen-to-electron ratio of LAB (C$_{18}$H$_{30}$); and the carbon content for $^{11}$C (Sec.~\ref{sec:bkg}). A plastic scintillator has about 30\% fewer hydrogen atoms per electron, which lowers the IBD background relative to the signal by the same fraction, but its internal radioactivity differs. IBD neutrons are captured on hydrogen in the reference case; Gd loading is treated as a variant (Sec.~\ref{sec:bkg}).

\subsection{Signal}
\label{sec:signal}

The differential cross section for $\nuebar$--$e$ elastic scattering is Eq.~(A5) of Vogel and Engel~\cite{VogelEngel:1989} with the neutrino magnetic moment and charge radius set to zero,
\begin{equation}
\frac{d\sigma}{dT} = \frac{2G_F^2 m_e}{\pi}\left[ g_R^2 + g_L^2\left(1-\frac{T}{E_\nu}\right)^2 - g_L g_R \frac{m_e T}{E_\nu^2} \right],
\label{eq:xsec}
\end{equation}
with $g_L = \tfrac{1}{2} + \swsq$ and $g_R = \swsq$, where $T$ is the kinetic energy of the recoil electron and $g_L$ includes the charged-current contribution. We use $\swsq = 0.23857$, the $\overline{\mathrm{MS}}$ value at zero momentum transfer~\cite{PDG:2020}, and do not include radiative corrections. $\sigma(\swsq)$ is therefore the precision on the tree-level parameter of Eq.~(\ref{eq:xsec}); relating it to the radiatively corrected low-energy value requires corrections to the signal rates and to their dependence on $\swsq$, which we do not evaluate.

For antineutrino energies above 2~MeV we use the Huber--Mueller conversion spectra~\cite{Huber:2011,Mueller:2011}, the latter for $^{238}$U, and below 2~MeV the summation spectra of Kopeikin \emph{et al.} for two years of irradiation~\cite{Kopeikin:2004}, so the conversion fits are not extrapolated below their range. The flux is normalized with the thermal power, the distance, the fission fractions, and the energies released per fission~\cite{Ma:2013}. We omit the antineutrinos from the $\beta$ decays of $^{239}$U and $^{239}$Np that follow neutron capture on $^{238}$U: the $^{239}$U endpoint of 1.26~MeV~\cite{Kopeikin:2004} limits the recoil energy to $T_{\max} = 2E_\nu^2/(2E_\nu + m_e) = 1.05$~MeV, at the lower edge of the analysis range. The flux uncertainties, constrained by the IBD measurement in the same detector, are treated in Sec.~\ref{sec:stat}.

\begin{figure}[t]
\includegraphics[width=\columnwidth]{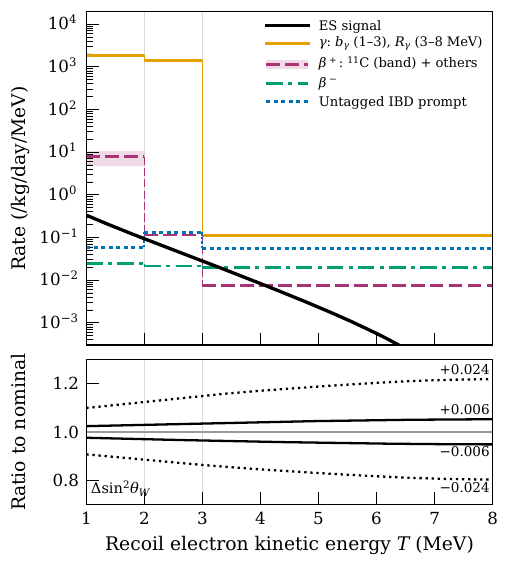}
\caption{Top: $\nuebar$--$e$ recoil spectrum $dR/dT$ (solid black) and the background levels per interval in visible energy at 25~\mwe\ before electron selection: singles assigned to $\gamma$ rays in 1--3~MeV~\cite{TAO:2026} and, in 3--8~MeV, the residual $\gamma$ rate $R_\gamma$, which is already a rate after selection~\cite{TEXONO:2010} (solid orange); cosmogenic $\beta^+$ emitters with $\fbp = 1$ (dashed; band, range of the $^{11}$C estimate); cosmogenic $\beta^-$ emitters~\cite{Conrad:2005} (dash-dotted); untagged IBD prompt events for $1-\varepsilon_n = 0.1$ (dotted). Bottom: ratio of the spectrum for $\swsq$ shifted by $\pm0.006$ (solid) and $\pm0.024$ (dotted) to the nominal spectrum.}
\label{fig:spectrum}
\end{figure}

The analysis uses three intervals of true recoil energy, 1--2, 2--3, and 3--8~MeV; detector resolution is not included. A resolution of $5\%/\sqrt{E}$ changes the requirements of the counting analysis by about 1\% or less; its effect on the template fit is given in Appendix~\ref{app:template}. In these intervals the signal rate per unit mass, $s$, is 0.186, 0.054, and 0.023~kg$^{-1}$\,day$^{-1}$, and its sensitivity to the mixing angle, $k = |\partial \ln s/\partial \swsq|$, is 4.38, 5.37, and 6.56 (Table~\ref{tab:inputs}). $k$ grows with $T$ because the factor $(1 - T/E_\nu)^2$ suppresses the $g_L^2$ term at high recoil energy and leaves more weight on $g_R^2$, whose logarithmic derivative is larger. A relative uncertainty $\sigma_s/s$ on the signal of one interval gives $\sigma(\swsq) = (\sigma_s/s)/k$, so the target of 0.006 requires the signal to be known to 2.6\%, 3.2\%, and 3.9\% in the three intervals. The lower panel of Fig.~\ref{fig:spectrum} shows how the signal spectrum changes with $\swsq$.

\subsection{Electron selection and survival probabilities}
\label{sec:selection}

Particle identification enters only through survival probabilities for a single electron selection, whatever information the selection uses (event topology, timing, or pulse shape):
\begin{itemize}
\item $\varepsilon_e$, the fraction of signal electrons that pass the electron selection. We use 1 as the reference value. In comparisons with a published simulation we use its value, 0.87 for LiquidO~\cite{LiquidO:2021}.
\item $\fg$, the fraction of $\gamma$ events that pass the electron selection.
\item $\fbp$, the fraction of positron events that pass the electron selection. It equals $1 - \varepsilon_{\beta^+}$, where $\varepsilon_{\beta^+}$ is the positron identification efficiency, and it is 1 without positron identification.
\end{itemize}
Both misidentification probabilities ask only whether an event is accepted as an electron; $\gamma$ rays and positrons need not be told apart. $\beta^-$ emitters produce real electrons, pass with $\varepsilon_e$, and form a floor that particle identification cannot lower (Sec.~\ref{sec:bkg}). Directional reconstruction, which uses the signal's preference for the direction away from the reactor, and, at greater depth, vetoes after muons can lower this floor, but neither is a parameter of this work (Sec.~\ref{sec:disc}).

In a real detector $\fg$ and $\fbp$ come from the same selection and may be correlated. We treat them as independent axes, and a given detector then traces a curve in the $(\fg, \fbp)$ plane (Sec.~\ref{sec:disc}). The fraction $f_C$ of $^{11}$C decays that survive a threefold-coincidence veto is kept separate from positron identification, with a reference value of 1 (Sec.~\ref{sec:bkg}).

%% file: sections/backgrounds.tex
\section{Backgrounds}
\label{sec:bkg}

Backgrounds are grouped by how the electron selection acts on them: $\gamma$ rays are reduced by $\fg$, positrons by $\fbp$, and electrons pass with $\varepsilon_e$. All inputs are published measurements or calculations. Published background spectra are rarely broken down by particle type, so assigning a measured background to one of these groups is a model choice; its basis is given for each component below. Table~\ref{tab:inputs} lists the values.

\begin{table*}[t]
\caption{Inputs per recoil-energy interval. $s$: signal rate integrated over the interval; $k = |\partial \ln s/\partial \swsq|$. Background rates are in kg$^{-1}$\,day$^{-1}$\,MeV$^{-1}$ before electron selection and vetoes ($R_\gamma$ is a rate after selection). The cosmogenic rates $b_{\beta^-}$, $b_{\beta^+}$, and $b_C$ are given for 25\,/\,300~\mwe; $b_\gamma$ (1--3~MeV) and $R_\gamma$ (3--8~MeV) are the same at both depths. $b_{\beta^-}$ does not include $^{12}$B from the capture of stopped $\mu^-$ (Sec.~\ref{sec:cosmo}). The $^{11}$C range follows from the scaling inputs (Sec.~\ref{sec:cosmo}). IBD rates are before neutron tagging, as ratios to the signal; the delayed $\gamma$ ray is from capture on hydrogen.}
\label{tab:inputs}
\begin{ruledtabular}
\begin{tabular}{ccccccccc}
Interval & $s$ & $k$ & $b_\gamma$ or $R_\gamma$ & $b_{\beta^-}$ & $b_{\beta^+}$ & $b_C$ ($^{11}$C) & IBD prompt & IBD delayed \\
(MeV) & (kg$^{-1}$\,day$^{-1}$) & & & & ($^{10}$C, $^{9}$C, $^{8}$B) & & / signal & $\gamma$ / signal \\
\hline
1--2 & 0.186 & 4.38 & $1.87\times10^{3}$ & $0.024$/$6.7\times10^{-4}$ & $0.013$/$2.1\times10^{-4}$ & 7.8/0.13 & 3.2 & 0.9 \\
 & & & & & & (4.7--10.6)/(0.08--0.17) & & \\
2--3 & 0.054 & 5.37 & $1.42\times10^{3}$ & $0.022$/$5.8\times10^{-4}$ & $0.12$/$1.9\times10^{-3}$ & 0 & 24 & 82 \\
3--8 & 0.023 & 6.56 & 0.109 & $0.020$/$5.4\times10^{-4}$ & $0.0076$/$1.6\times10^{-4}$ & 0 & 119 & 0 \\
\end{tabular}
\end{ruledtabular}
\end{table*}

\subsection{$\gamma$-ray backgrounds}
\label{sec:gamma}

For 1--3~MeV we use the singles measured in the commissioning of JUNO-TAO~\cite{TAO:2026}. Within $R < 650$~mm, about 1~t of Gd-loaded liquid scintillator, TAO records about 47~Hz between 0.7 and 12~MeV. We divide this rate among the intervals with the shape of the singles spectrum in Fig.~24(c) of the same paper, given in entries for the central 20\% of the volume, which covers 0.7--3~MeV, so the whole rate is placed in this range, which takes $b_\gamma$ on the high side, and assign everything except cosmogenic $\beta$ decays to $\gamma$ rays. TAO does not separate its singles by component, so the $\beta$ part is our cosmogenic model (Sec.~\ref{sec:cosmo}) at the TAO muon flux, and it is below 1\%. Reactor IBD events, less than 0.1\% of the singles, are not subtracted. This gives $b_\gamma = 1.87\times10^{3}$ and $1.42\times10^{3}$~kg$^{-1}$\,day$^{-1}$\,MeV$^{-1}$ in 1--2 and 2--3~MeV, a rate per unit fiducial mass in a tonne-scale detector, measured inside a 2.8~t target surrounded by a 3.3~t LAB buffer, 1.2~m of water, polyethylene, and lead [Sec.~2 of Ref.~\cite{TAO:2026}].

The singles spectrum shows the $\gamma$ lines of $^{40}$K, $^{214}$Bi, and $^{208}$Tl, but it may also contain $\beta$ decays from material radioactivity; assigning all of it to $\gamma$ rays takes the part that $\fg$ acts on at its largest. Because the TAO singles are dominated by natural radioactivity, we use the same $b_\gamma$ at 25 and 300~\mwe. The muon flux at TAO, 35.3~m$^{-2}$\,s$^{-1}$ [Sec.~7 of Ref.~\cite{TAO:2026}], is comparable to that at our site, so any muon-induced part corresponds to the site and is overestimated at 300~\mwe.

Above 3~MeV no singles spectrum has been published for a liquid scintillator detector at shallow depth. In 3--8~MeV we therefore treat the $\gamma$ rate that remains after the electron selection, $R_\gamma$, as a parameter of its own. The nearest published number is the singles rate of STEREO at about 15~\mwe\ at a research reactor: at most 13~s$^{-1}$ in 2--10~MeV for a 1.6~t target, or about 90~kg$^{-1}$\,day$^{-1}$\,MeV$^{-1}$~\cite{STEREO:2018}. It is quoted as a maximum that varies with conditions in the reactor hall, and its high-energy $\gamma$ rays come from neutron capture on iron and aluminum and from $^{16}$N decays~\cite{STEREO:2018}, so it does not represent a commercial-reactor site.

We take the reference $R_\gamma$ from TEXONO, which measured this interval at a commercial reactor under about 30~\mwe: 0.109~kg$^{-1}$\,day$^{-1}$\,MeV$^{-1}$ after its event selection [Fig.~13 of Ref.~\cite{TEXONO:2010}] and after subtraction of the expected signal, a rate of the same kind as $R_\gamma$, although it is a composite residual of the selected spectrum that we treat as one rate. TEXONO attributes it to high-energy $\gamma$ rays from neutron capture in surrounding materials and to cosmic-ray events without a veto tag~\cite{TEXONO:2010}. It is about three orders of magnitude below the STEREO singles. In 3--8~MeV, $R_\gamma$ takes the place of $\fg b_\gamma$ (Sec.~\ref{sec:bkgmodel}).

\subsection{Cosmogenic nuclides}
\label{sec:cosmo}

For the $\beta^-$ emitters $^{12}$B, $^{8}$Li, $^{6}$He, and $^{9}$Li plus $^{8}$He and the $\beta^+$ emitters $^{9}$C and $^{8}$B we take the production rates in the 25 and 300~\mwe\ rows of Table~VII of Conrad \emph{et al.}~\cite{Conrad:2005}. The fraction of decays in each interval follows from the ENSDF $\beta$ spectra. The visible energy includes the $\beta$ particle, $\gamma$ rays from bound daughter states, and positron annihilation, but not $\alpha$ particles or neutrons from the breakup of the daughter. At 25~\mwe\ the $\beta^-$ rate is about 0.02~kg$^{-1}$\,day$^{-1}$\,MeV$^{-1}$ in each interval, 0.13 times the signal at 1--2~MeV and about 4 times the signal at 3--8~MeV. These events form the electron floor. Table~VII does not include $^{12}$B from the capture of stopped $\mu^-$ on carbon, which Conrad \emph{et al.} treat separately with a veto after stopping muons [Sec.~IV of Ref.~\cite{Conrad:2005}]. We estimate it at 340--900~t$^{-1}$\,day$^{-1}$ at 25~\mwe; unless it is vetoed, with a dead time of 5--14\% for a 1~t detector, it raises the $\beta^-$ rate by 1.5--6 times depending on the interval, changes the 10~t$\cdot$yr entries of Table~\ref{tab:limits} by less than 5\%, and lowers the 3--8~MeV significance $Z$ of Sec.~\ref{sec:res_map} from 5.4 to 3.8--4.7.

$^{11}$C ($\beta^+$, endpoint 0.96~MeV) is the largest cosmogenic background at 1--2~MeV. We assume that both annihilation $\gamma$ rays are absorbed, so all decays fall in this interval with visible energies of 1.02--1.98~MeV. Partial absorption would move events below 1~MeV, so the assumption takes the $^{11}$C background at its largest. Table~VII of Conrad \emph{et al.} does not include $^{11}$C. We scale the $^{11}$C yields measured by KamLAND~\cite{KamLAND:2010} and Borexino~\cite{Borexino:2013} at mean muon energies of 260 and 283~GeV to the mean muon energy at 25~\mwe\ with a power law, using the exponent 0.703 calculated by KamLAND with FLUKA, and multiply by the muon flux of Conrad \emph{et al.} (Appendix~\ref{app:cosmo}). The result, our reference $^{11}$C rate, is 7.8~kg$^{-1}$\,day$^{-1}$ at 25~\mwe, about 40 times the signal at 1--2~MeV. Varying the mean muon energy (10--17~GeV), the exponent (0.70--0.77), and the measured yields ($\pm1\sigma$) gives 4.7--10.6~kg$^{-1}$\,day$^{-1}$. $^{10}$C is scaled by the same factor. We found no published $^{11}$C rate measured at a depth of tens of m.w.e.

The vetoes that suppress cosmogenic backgrounds in deep detectors do not carry over to this depth. The 3~s muon--hadron veto of Conrad \emph{et al.}, with a dead time of 4.2\% at 300~\mwe\ [Table~IV of Ref.~\cite{Conrad:2005}], removes short-lived $\beta^-$ emitters but not $^{11}$C (half-life 20~min); scaled by the muon flux, its dead time for the same detector at 25~\mwe\ is 99.9\%. A threefold-coincidence veto (TFC) of $^{11}$C, which uses the muon track and the spallation neutron~\cite{BorexinoTFC:2021}, keeps only about 30\% of the exposure at 25~\mwe\ for $f_C = 0.3$, even with the veto radius reduced from 1.2~m to 10~cm (Appendix~\ref{app:cosmo}). The reference calculation therefore uses no veto ($f_C = 1$) and leaves $^{11}$C to positron identification. At 300~\mwe\ the cosmogenic rates are about 1/37 of those at 25~\mwe, and $^{11}$C and $^{10}$C about 1/62.

\subsection{Inverse beta decay}
\label{sec:ibd}

IBD is the largest reactor-correlated background. Its cross section is the first-order expression of Vogel and Beacom~\cite{VogelBeacom:1999}, scaled up by 1.04\% to the normalization used by Daya Bay~\cite{DayaBay:2021}, with the flux of Sec.~\ref{sec:signal}. 
After normalization to the measured IBD rate, the flux shape is taken from the unfolded Daya Bay spectrum~\cite{DayaBay:2021} adjusted to the Hanbit fission fractions (Sec.~\ref{sec:stat}). The prompt visible energy is $E_\nu - 0.782$~MeV. Before neutron tagging, the prompt events are 3, 24, and 119 times the signal in 1--2, 2--3, and 3--8~MeV. The 2.2~MeV $\gamma$ ray from neutron capture on hydrogen, with the shape measured by TAO [Fig.~24(d) of Ref.~\cite{TAO:2026}], is 82 times the signal at 2--3~MeV.

Events with a tagged neutron are removed, and in the analysis modeled here their number normalizes the antineutrino flux (Sec.~\ref{sec:stat}). The untagged fraction $1 - \varepsilon_n$ occurs only with the reactor on, so reactor-off data cannot remove it. It is predicted from the tagged count and $\varepsilon_n$ and subtracted, and its prompt and delayed parts are reduced by $\fbp$ and $\fg$. Untagged events gather near the edge of the detector, where annihilation $\gamma$ rays also escape, so their prompt spectrum can differ from that of tagged events; we assign a 10\% uncertainty to its shape in each interval (Sec.~\ref{sec:stat}). A fiducial cut on the prompt vertex, with the neutron capture searched in the whole detector, reduces both the untagged fraction and this difference at the cost of fiducial mass; we do not model this trade-off and keep $\varepsilon_n$ and the shape uncertainty as inputs.

The reference target has no Gd. We assume $\varepsilon_n = 0.9$ and an absolute uncertainty $\delta\varepsilon_n = 4\times10^{-3}$, comparable to the neutron-detection uncertainty of the Double Chooz hydrogen-capture analysis (0.42\%)~\cite{DCnH:2016} and to the uncorrelated detector uncertainty of the Daya Bay hydrogen-capture analysis (0.57\%)~\cite{DayaBaynH:2016}. Both come from detectors of tens of tonnes, and a tonne-scale detector may do worse. The results depend on this value: at 0.55\%, slightly below the Daya Bay value, the $\fg$ limit at $\fbp = 0.1$ shrinks by 10\% (Table~\ref{tab:extra}). The commissioning analysis of TAO, a tonne-scale Gd-loaded detector at shallow depth, does not use hydrogen captures because the 2.2~MeV region overlaps with $^{214}$Bi and $^{208}$Tl backgrounds, and reports a delayed-energy efficiency of $74.6\pm4.0\%$ and a total IBD selection efficiency of $46.6\pm5.0\%$ [Sec.~8.1 and Table~3 of Ref.~\cite{TAO:2026}]. Our $\varepsilon_n$ and $\delta\varepsilon_n$ are therefore targets rather than demonstrated values (dependence on $\varepsilon_n$ in Sec.~\ref{sec:res_pid}); uncertainties of 4--5\% would exceed the 2.9\% at which the floor alone reaches 0.006 (Table~\ref{tab:extra}). Gd loading is treated as a variant with $\varepsilon_n = 0.97$ (assumed) and $\delta\varepsilon_n = 8.4\times10^{-3}$ measured by STEREO~\cite{STEREO:2020}. Tagged IBD prompt events also form an in-situ positron sample with which $\fbp$ can be calibrated.

\subsection{Background model}
\label{sec:bkgmodel}

The reactor-independent background in interval $i$ is
\begin{equation}
B_i = \left[ \fg\, b_{\gamma,i} + \varepsilon_e\, b_{\beta^-,i} + \fbp\left( b_{\beta^+,i} + f_C\, b_{C,i} \right) \right] \Delta T_i ,
\label{eq:bkg}
\end{equation}
where $\Delta T_i$ is the width of the interval, $b_{\beta^+,i}$ includes $^{10}$C, $^{9}$C, and $^{8}$B, and $b_{C,i}$ is the $^{11}$C rate. In 3--8~MeV, $R_\gamma$ replaces $\fg b_{\gamma,i}$. Untagged IBD events add the reactor-correlated residual $(1 - \varepsilon_n)(\fbp P_i + \fg D_i)$, where $P_i$ and $D_i$ are the IBD prompt and delayed-$\gamma$ rates in the interval. When $\fg$ and $\fbp$ go to zero, $\varepsilon_e b_{\beta^-,i}$ remains; this is the electron floor, and in 3--8~MeV $R_\gamma$ remains as well.

The upper panel of Fig.~\ref{fig:spectrum} shows these components with the signal spectrum at 25~m.w.e. In 1--3~MeV the singles exceed the signal by four orders of magnitude, and at 1--2~MeV $^{11}$C is the next largest component. In 3--8~MeV the reference $R_\gamma$, already a rate after selection, is about 24 times the signal, and the untagged IBD prompt events for $1 - \varepsilon_n = 0.1$ are about 12 times the signal.

The model omits two effects. Neutron-capture $\gamma$ rays from muon-induced neutrons scale with the muon flux, which in the cosmogenic model is 2.5 times that at TAO, but $b_\gamma$ is not scaled; at the site itself the measured flux is comparable to that at TAO. Proton recoils from fast neutrons are not treated separately; they are taken to be part of the TAO singles and are therefore assigned to $\gamma$ rays here; since topology does not reject them, they belong to the electron-like residual of Sec.~\ref{sec:res_exposure} unless pulse-shape discrimination removes them.

%% file: sections/statistics.tex
\section{Statistical treatment}
\label{sec:stat}

The calculations of this work were done with Python code written and run by Claude Code (Anthropic, Claude Opus 5.5) under the author's direction. The author fixed the inputs and the acceptance criteria before each calculation and verified the results by reproducing published values, by comparing tables with figures, and by recomputing the interval signal rates with an independent code of his own. The statistical model of this section was also implemented separately with ChatGPT (OpenAI, Sol 6.2) as an internal cross-check.

\subsection{Reactor-on/off counting}
\label{sec:onoff}

In each interval the signal is obtained by subtracting from the reactor-on count the reactor-off count, scaled by the ratio of live times, and the predicted untagged IBD events. We take the ratio of reactor-off to reactor-on time to be $r = 1/11$, which corresponds to an 18-month cycle of the Korean OPR-1000 reactors~\cite{LeeLee:2023} with the 46-day outage recorded by NEOS at the same reactor~\cite{NEOS:2017}; longer outages improve the results. Reactor-off data still contain antineutrinos from spent fuel and long-lived fission products, about 1\% of the reactor-on signal at 1--2~MeV after the first day of an outage [Table~4 of Ref.~\cite{Kopeikin:2004}]; excluding that day and taking the tagged IBD count for the normalization also as reactor-on minus scaled reactor-off cancels most of this, leaving a bias of about $0.1\sigma$. The exposure $X$ is the fiducial mass times the reactor-on time, and the expected signal in interval $i$ is $S_i = \varepsilon_e s_i X$.

The expected uncertainty on $\swsq$ is obtained by linear error propagation at the expected (Asimov) values, without likelihood scans or pseudo-experiments:
\begin{equation}
\sigma(\swsq) = \left( J^{\mathsf T} V^{-1} J \right)^{-1/2}, \qquad J_i = \frac{\partial S_i}{\partial \swsq} = k_i S_i ,
\label{eq:sigma}
\end{equation}
which is equivalent to $\Delta\chi^2 = 1$ in the Gaussian approximation. The three intervals are combined; contributions of single intervals are discussed separately.

\subsection{Covariance}
\label{sec:cov}

The covariance $V$ is the sum of the following terms, written for the event counts in the intervals.
\begin{itemize}
\item Counting statistics: the Poisson variance of the reactor-on count, $S_i + B_i X + R_i$, and of the scaled reactor-off count, $B_i X/r$, uncorrelated between intervals. $B_i$ is the background of Eq.~(\ref{eq:bkg}) and $R_i = (1 - \varepsilon_n)(\fbp P_i + \fg D_i) X$ the untagged IBD events. The statistical uncertainty of the tagged sample used for the IBD normalization, $[(1-q_i) S_i + R_i]/\sqrt{N_{\rm tag}}$, with $N_{\rm tag} = \varepsilon_n \times 4.61$~kg$^{-1}$\,day$^{-1} \times X$ (0.08\% at 1~t$\cdot$yr), fully correlated between intervals, is included here; it treats the tagged sample as free of background and omits the variance of the scaled reactor-off tagged count, which residual antineutrinos make 4--6\% of that of the reactor-on count. For hydrogen capture at shallow depth, accidental coincidences can be comparable to IBD in this sample; their subtraction falls under the purity requirement of Sec.~\ref{sec:res_exposure}.
\item Background stability: $\delta B_i X$, the uncertainty in transferring the background measured with the reactor off to the reactor-on period (Sec.~\ref{sec:delta}).
\item Neutron-tagging efficiency: $\delta\varepsilon_n = 4\times10^{-3}$ enters both the normalization, which divides the tagged count by $\varepsilon_n$, and the untagged events, as $(\delta\varepsilon_n/\varepsilon_n)[(1-q_i) S_i + (\fbp P_i + \fg D_i) X]$, fully correlated between intervals and between the two.
\item Untagged IBD shape: 10\% of $(1 - \varepsilon_n) \fbp P_i X$ in each interval, uncorrelated between intervals (Sec.~\ref{sec:ibd}).
\item IBD normalization: 0.81\% of $(1 - q_i) S_i$, fully correlated, where $q_i$ is the fraction of the signal from antineutrinos below the IBD threshold of 1.8~MeV (4.3\% at 1--2~MeV, zero above). The 0.81\% combines the normalization uncertainties of Conrad \emph{et al.} that apply to a hydrogen-capture detector: the IBD cross section (0.2\%), the electron-to-free-proton ratio (0.6\%), and the energy scale (0.5\%) [p.~9 and Table~VIII of Ref.~\cite{Conrad:2005}].
\item Flux below the IBD threshold: 6\% of $q_i S_i$, fully correlated, from the uncertainty that Kopeikin \emph{et al.} quote for their spectra below 3~MeV~\cite{Kopeikin:2004}.
\item Shape residual after normalization: the covariance of the unfolded Daya Bay spectrum~\cite{DayaBay:2021} transferred to the Hanbit fission fractions, which gives 0.79\%, 0.20\%, and 0.42\% of $S_i$ with correlation coefficients $-0.94$ (1--2 and 2--3~MeV), 0.83 (2--3 and 3--8~MeV), and $-0.92$ (1--2 and 3--8~MeV).
\end{itemize}

The last three terms are the uncertainty of the signal prediction. For comparison without IBD normalization, they are replaced by the Huber--Mueller flux uncertainty, 4.1\%, 4.3\%, and 5.2\% in the three intervals and fully correlated [Tables~VII--IX of Ref.~\cite{Huber:2011}; 15\% for $^{238}$U~\cite{Mueller:2011}]; this omits the spectral excess near 5~MeV and is therefore optimistic. The tagging-efficiency and tagged-sample terms then keep only their parts from untagged events. The values and correlations are collected in Table~\ref{tab:syst} (Appendix~\ref{app:syst}).

\subsection{Background stability $\delta$}
\label{sec:delta}

$\delta$ plays the role that the normalization uncertainty of the reactor-off background plays in IBD experiments. There the signal exceeds the background by a factor of tens at commercial near detectors and is comparable to it at research reactors near the surface. In $\nuebar$--$e$ scattering the background exceeds the signal several times even near the requirements, so $\delta$ weighs more. $\delta$ includes not only hardware stability but also environmental differences between the reactor-on and reactor-off periods: when outages fall in one season, seasonal components such as radon remain in the difference (Sec.~\ref{sec:disc}). $\delta$ is a free parameter like $\fg$ and $\fbp$. Where it is not varied, it is fixed at 0.4\%, the hardware stability demonstrated by TEXONO [Table~V of Ref.~\cite{TEXONO:2010}], a combined limit from control samples that does not include environmental differences between reactor-on and reactor-off periods; Sec.~\ref{sec:res_exposure} gives the limits on $\delta$ as a function of $\fg$ and $\fbp$.

The correlation $\rho_\delta$ of $\delta$ between intervals is not known. We evaluate $\rho_\delta = 0$, 0.5, and 1 and keep the largest $\sigma(\swsq)$. Negative correlations, as from a gain shift that moves events across an interval boundary, give a smaller $\sigma$ at the points we checked, because $J$ has the same sign in all intervals and a background shift of opposite signs is less like a change of the signal. Within an interval $\delta$ is fully correlated. The background uncertainties assumed in earlier projections are defined per narrow bin and uncorrelated between bins; Appendix~\ref{app:syst} gives the rule we use to compare them with $\delta$.

\subsection{Systematic floor and requirements}
\label{sec:floor}

We call $\sigma(\swsq)$ at infinite exposure, where the counting terms vanish, the systematic floor. For $\fg, \fbp \to 0$ the floor is about 0.0018 and is set mainly by the signal-prediction terms and the neutron-tagging efficiency. The requirement for a target is the region of $(\fg, \fbp)$ in which $\sigma(\swsq) \le 0.006$ (or 0.024) at a given exposure and $\delta$; the contours of Fig.~\ref{fig:map} are its boundary.

To judge whether the signal of a single interval stands out at all, independent of how well it is predicted, we also use $Z_i = S_i / (V_{ii} - V_{ii}^{\rm pred})^{1/2}$, where $V^{\rm pred}$ contains the three signal-prediction terms and the tagging-efficiency and tagged-sample terms except their parts from untagged events alone.

%% file: sections/results.tex
\section{Results}
\label{sec:results}

We give the requirements for the main target $\sigma(\swsq) = 0.006$, the precision of all neutrino data combined, and for the comparison target 0.024, the level of recent projections. Unless stated otherwise, the results are for $\varepsilon_e = 1$, $\delta = 0.4\%$ with $\rho_\delta$ taken as the worst of 0, 0.5, and 1, the reference $^{11}$C rate (7.8~kg$^{-1}$\,day$^{-1}$), $R_\gamma = 0.109$~kg$^{-1}$\,day$^{-1}$\,MeV$^{-1}$ in 3--8~MeV, and a target without Gd.

\subsection{Requirement map}
\label{sec:res_map}

\begin{figure*}[t]
\includegraphics[width=\textwidth]{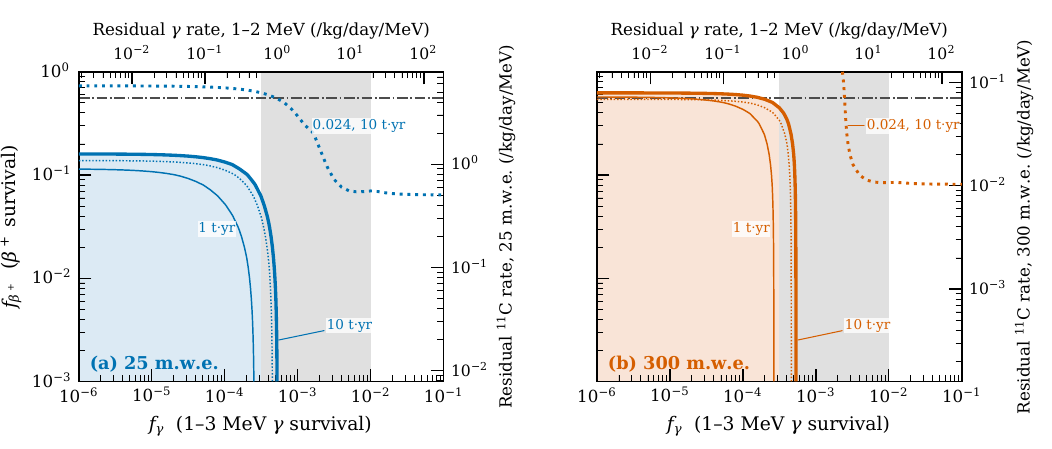}
\caption{Requirement map in the $(\fg, \fbp)$ plane at (a) 25~\mwe\ and (b) 300~m.w.e. Solid lines: $\sigma(\swsq) = 0.006$ for 1~t$\cdot$yr (thin) and 10~t$\cdot$yr (thick); the shaded region reaches 0.006 at 10~t$\cdot$yr. Dotted line: $\sigma = 0.024$ at 10~t$\cdot$yr. Dash-dotted line: $\fbp = 0.56$, the limit of o-Ps time tagging. Gray band: e$^-$/$\gamma$ misidentification of the LiquidO simulation for 2~MeV $\gamma$ rays at 87\% electron efficiency, $3.1\times10^{-4}$--$1.0\times10^{-2}$~\cite{LiquidO:2021}; mapping it onto $\fg$ for 1--3~MeV is our interpretation. Top axis: residual $\gamma$ rate $\fg b_\gamma$ at 1--2~MeV; right axis: residual $^{11}$C rate $\fbp b_C$. The flat part of the 0.024 contour at large $\fg$ comes from the 3--8~MeV interval alone, with $R_\gamma$ at the TEXONO level. Thin dotted line: $\sigma = 0.006$ at 10~t$\cdot$yr for $\varepsilon_e = 0.87$, the electron efficiency of the LiquidO band; all other contours are for $\varepsilon_e = 1$.}
\label{fig:map}
\end{figure*}

Figure~\ref{fig:map} shows the contours in the $(\fg, \fbp)$ plane on which $\sigma(\swsq)$ equals the target, at 25~\mwe\ (left) and 300~\mwe\ (right) for exposures of 1 and 10~t$\cdot$yr; the contour for infinite exposure nearly coincides with that for 10~t$\cdot$yr (Sec.~\ref{sec:res_exposure}) and is not drawn. Solid contours are for 0.006 and dotted ones for 0.024; the region below and to the left of a contour meets the target. The top axis converts $\fg$ into the residual $\gamma$ rate at 1--2~MeV and the right axis converts $\fbp$ into the residual $^{11}$C rate. Published performance appears only as ranges: the vertical band covers the $\fg$ of three LiquidO simulation configurations with 3\% photodetection efficiency [Fig.~2(c) of Ref.~\cite{LiquidO:2021}], and the horizontal line is the limit of time tagging by ortho-positronium (o-Ps) formation in ordinary liquid scintillator, $\fbp = 0.56$ (Sec.~\ref{sec:disc}).

At 25~\mwe\ the comparison target 0.024 is reached with $\fg$ of a few times $10^{-3}$ when positron identification is strong ($\fbp = 0.1$), or with positron identification at the o-Ps level ($\fbp \lesssim 0.7$) when $\fg$ is small. For the main target of 0.006 the $\fg$ requirement at the same $\fbp = 0.1$ is about 14 times stricter at 10~t$\cdot$yr, and positron identification must reach $\fbp \lesssim 0.16$, beyond o-Ps tagging. Without positron identification ($\fbp = 1$) even 0.024 is out of reach at the reference $^{11}$C rate, a statement that depends on that rate (Sec.~\ref{sec:res_pid}).

With strong positron identification ($\fbp \le 0.01$), 0.006 requires $\fg \lesssim 2.2\times10^{-4}$ at 1~t$\cdot$yr and $4.9\times10^{-4}$ at 10~t$\cdot$yr (Table~\ref{tab:limits}). The residual $\gamma$ rate at 1--2~MeV is then 0.4--0.9~kg$^{-1}$\,day$^{-1}$\,MeV$^{-1}$, two to five times the signal, and the singles of a shallow tonne-scale scintillator detector must be reduced by $(2\text{--}5)\times10^{3}$. When $\fg$ is as small as $10^{-5}$, $\fbp \lesssim 0.11$ (1~t$\cdot$yr) to 0.16 (10~t$\cdot$yr). The two requirements trade against each other: at $\fbp = 0.1$ the $\fg$ requirement tightens to $2.1\times10^{-5}$ (1~t$\cdot$yr) and $2.1\times10^{-4}$ (10~t$\cdot$yr). With the cosmogenic rates scaled to the muon flux measured at the site, about one third of that of the 25~\mwe\ configuration, the positron requirement at 10~t$\cdot$yr relaxes to $\fbp \lesssim 0.30$ (0.22--0.43 over the scaling range), while the $\fg$ requirement at $\fbp = 0.01$ changes by 6\% (Table~\ref{tab:limits}).

\begin{table*}[t]
\caption{Upper limits on $\fg$ and $\fbp$ for the main target $\sigma(\swsq) \le 0.006$ and the comparison target $\le 0.024$. ``none'': the target is met over the whole range (up to 1). ``none$^*$'': met even at $\fg = 1$ because the 3--8~MeV interval alone reaches 0.024 with $R_\gamma$ fixed at the TEXONO level. ``site'': cosmogenic rates scaled to the muon flux measured at the site, about 28~m$^{-2}$\,s$^{-1}$ (Appendix~\ref{app:cosmo}); the scaling range gives 3.1--4.4, 5.1--5.2, and 0.22--0.43 for the first three entries.}
\label{tab:limits}
\begin{ruledtabular}
\begin{tabular}{cc ccc ccc}
 & & \multicolumn{3}{c}{$\sigma(\swsq) \le 0.006$} & \multicolumn{3}{c}{$\sigma(\swsq) \le 0.024$} \\
\cline{3-5} \cline{6-8}
Depth & Exposure & $10^4\fg$ & $10^4\fg$ & $\fbp$ & $10^3\fg$ & $10^3\fg$ & $\fbp$ \\
 & (t$\cdot$yr) & ($\fbp = 0.1$) & ($\fbp = 0.01$) & ($\fg = 10^{-5}$) & ($\fbp = 0.1$) & ($\fbp = 0.01$) & ($\fg = 10^{-5}$) \\
\hline
25~\mwe & 1 & 0.21 & 2.2 & 0.11 & 1.8 & 2.4 & 0.67 \\
 & 10 & 2.1 & 4.9 & 0.16 & 2.9 & none$^*$ & 0.73 \\
 & $\infty$ & 2.5 & 5.4 & 0.17 & 3.3 & none$^*$ & 0.74 \\
25~\mwe, site & 10 & 3.8 & 5.2 & 0.30 & 3.5 & none$^*$ & none \\
300~\mwe & 1 & 2.5 & 2.6 & 0.56 & 2.4 & 2.7 & none \\
 & 10 & 5.2 & 5.3 & 0.62 & 4.0 & none$^*$ & none \\
 & $\infty$ & 5.7 & 5.8 & 0.63 & 5.1 & none$^*$ & none \\
\end{tabular}
\end{ruledtabular}
\end{table*}

The contribution of each interval depends on performance (Table~\ref{tab:intervals}, Appendix~\ref{app:syst}). With strong particle identification [25~\mwe, $(\fg, \fbp) = (10^{-5}, 0.01)$] the 2--3~MeV interval determines the result; when $\fg$ is at its limit, or at depth, the 1--2~MeV interval does, and in between the two contribute comparably. The 3--8~MeV interval adds little to $\sigma$ (removing it raises $\sigma$ by 0--9\%), but for $\fbp \le 0.1$ its signal would be seen with an expected $Z = 5$--9 at 10~t$\cdot$yr (25 and 300~\mwe) with $R_\gamma$ at the TEXONO level, falling to about 1 if $R_\gamma$ is ten times larger; the 0.006 limits do not tighten as $R_\gamma$ grows. With weak positron identification ($\fbp \gtrsim 0.56$), $Z$ in 3--8~MeV stays near 1 at any exposure because untagged IBD prompt events cover this interval. In an organic scintillator at shallow depth, a measurement restricted to 3--8~MeV, as TEXONO made with CsI(Tl), therefore also requires positron rejection.

\subsection{Exposure and the systematic floor}
\label{sec:res_exposure}

\begin{figure}[t]
\includegraphics[width=\columnwidth]{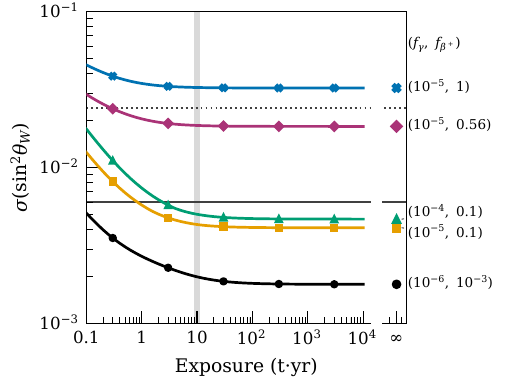}
\caption{$\sigma(\swsq)$ versus exposure at 25~\mwe\ for representative $(\fg, \fbp)$; symbols on the curves only identify them; markers at the right give the infinite-exposure limit. $(10^{-6}, 10^{-3})$ lies near the floor set by the signal prediction and the neutron-tagging efficiency; $(10^{-5}, 0.56)$ corresponds to o-Ps tagging at its limit and $(10^{-5}, 1)$ to no positron identification. Horizontal lines: 0.006 (solid) and 0.024 (dotted). The vertical line marks 10~t$\cdot$yr.}
\label{fig:exposure}
\end{figure}

Figure~\ref{fig:exposure} shows $\sigma(\swsq)$ versus exposure for representative performance points at 25~m.w.e. Between 1 and 10~t$\cdot$yr, $\sigma$ passes from the statistics-dominated regime to the systematic floor and decreases little beyond, so the requirements at 10~t$\cdot$yr and at infinite exposure are nearly the same (Table~\ref{tab:limits}). An exposure of 10~t$\cdot$yr corresponds to a fiducial mass of 2--3~t operated for three to five years, close to the practical limit for a detector at such a site. Whether the main target is reached is therefore decided by detector performance rather than by exposure.

The terms that form the floor change with performance. At 10~t$\cdot$yr with $\fg = 4\times10^{-4}$ and $\fbp = 0.01$, close to the $\fg$ limit in Table~\ref{tab:limits}, $\delta$ accounts for about two thirds of the variance (each share is the decrease of the variance when that term is removed, so the shares need not add up to one). With $\fg = 10^{-5}$ and $\fbp = 0.1$, the IBD terms (tagging efficiency and prompt shape) are the largest, about 75\%. With $\fbp = 0.01$, the signal prediction (about 65\%) and the tagging efficiency, through the normalization (about 25\%), remain. The first two can be reduced on the detector side: $\delta$ by measuring and monitoring the background stability, the IBD residual by neutron tagging and positron identification. The signal-prediction term is fixed by the accuracy of the IBD normalization and of the measured spectrum and is not reduced by particle identification. At $(\fg, \fbp) = (10^{-6}, 10^{-3})$ the target 0.006 is reached at about 0.07~t$\cdot$yr, and the floor settles at about 0.0018.

\begin{figure}[t]
\includegraphics[width=\columnwidth]{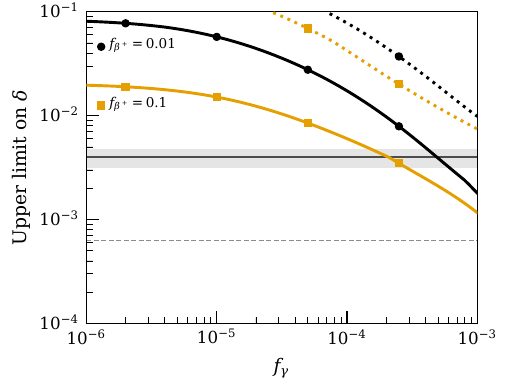}
\caption{Largest $\delta$ that still gives $\sigma(\swsq) \le 0.006$ (solid) or $\le 0.024$ (dotted), versus $\fg$, at 25~\mwe\ and 10~t$\cdot$yr, for $\fbp = 0.01$ (circles) and 0.1 (squares). The limit was searched up to $\delta = 10\%$; where a curve leaves the top of the panel, any $\delta \le 10\%$ suffices. Horizontal line: hardware stability demonstrated by TEXONO, 0.4\%~\cite{TEXONO:2010}. Gray band: bin-to-bin background-shape uncertainties assumed in Refs.~\cite{Delgadillo:2026,Cao:2026}, converted to 1~MeV intervals (0.32--0.47\%); dashed line: the optimistic 0.2\% of Ref.~\cite{Delgadillo:2026}, converted in the same way (0.063\%).}
\label{fig:delta}
\end{figure}

Figure~\ref{fig:delta} shows the largest $\delta$ that still allows 0.006 at 10~t$\cdot$yr, as a function of $\fg$. At $\fg = 10^{-5}$, $\delta$ up to 1.5\% ($\fbp = 0.1$) or 6\% ($\fbp = 0.01$) is allowed. At $\fg = 4\times10^{-4}$, close to the $\fg$ limit in Table~\ref{tab:limits}, the allowed $\delta$ narrows to 0.25--0.5\%, the level of the 0.4\% hardware stability demonstrated by TEXONO. The band shows the assumptions of earlier projections converted with the rule of Appendix~\ref{app:syst}; the 1.0\% and 1.5\% of Ref.~\cite{Cao:2026} become 0.32\% and 0.47\% for a 1~MeV interval. Better particle identification relaxes the $\delta$ requirement, while near the $\fg$ limit the stability demonstrated for hardware must hold for the whole reactor-on/off difference.

At the exposures considered here, IBD normalization is a precondition for this floor. Without it, the flux-model uncertainty of 4--5\% per interval keeps $\sigma$ at 0.0073--0.0102 at 10~t$\cdot$yr for $(\fg, \fbp) = (10^{-5}, 0.01)$, $(10^{-5}, 0.1)$, $(10^{-4}, 0.1)$, and $(3\times10^{-4}, 0.05)$, short of 0.006; with normalization the same points give 0.0022--0.0055. Only at exposures far beyond 10~t$\cdot$yr would the different slopes of the three intervals fix the normalization from the data alone, a consequence of the fully correlated flux uncertainty assumed. After normalization, the shape residual raises $\sigma$ by only 2--3\% when the measured Daya Bay spectrum is used, but by 10--19\% when the Huber--Mueller prediction is used, because of the excess near 5~MeV. In an organic scintillator, IBD is both the largest reactor-correlated background and the normalization of the measurement.

Calibrations that enter the signal or its normalization directly set further requirements (Table~\ref{tab:extra}, Appendix~\ref{app:syst}). Taking as the limit the value at which the most sensitive entry of Table~\ref{tab:limits} at 10~t$\cdot$yr shrinks by 10\%, the neutron-tagging efficiency must be known to 0.55\% (absolute), close to the 0.4\% assumed (Sec.~\ref{sec:ibd}), the energy scale to 0.9\%, the electron efficiency of the selection to 0.9\% in each interval (0.7\% if the uncertainty is common to all intervals), and the purity of the tagged IBD sample used for normalization to 0.7\%. Each limit holds for that term alone; with the tagging efficiency at 0.4\%, the other three must together be known to 0.4--0.5\%. Uncertainties of 1\% in these terms raise the floor to 0.0024--0.0032. Table~\ref{tab:extra} also bounds electron-like events among the singles, such as internal $\beta$ decays, $\beta$--$\gamma$ deposits, and proton recoils from fast neutrons that topology cannot reject, which $\fg$ does not reduce: by the same criterion they must stay below about 0.03~kg$^{-1}$\,day$^{-1}$\,MeV$^{-1}$ at 1--3~MeV, one sixth of the signal at 1--2~MeV, or $2\times10^{-5}$ of the singles. Such events take the place of misidentified $\gamma$ rays, so the $\gamma$ condition applies in effect to $\fg + \eta$, where $\eta$ is the electron-like fraction of the singles.

\subsection{Positron identification and depth}
\label{sec:res_pid}

At 25~\mwe\ without positron identification ($\fbp = 1$), the main target 0.006 is not reached at any exposure in the counting analysis over the whole range of the $^{11}$C estimate ($\sigma$ at infinite exposure 0.023--0.038). o-Ps time tagging at its limit in ordinary liquid scintillator ($\fbp \approx 0.56$) does not reach it either (0.013--0.021). With the cosmogenic rates scaled to the site muon flux the two values become 0.016 and 0.009, still above the target. The causes are $^{11}$C at 1--2~MeV and the untagged IBD prompt events, and at this depth the threefold-coincidence veto of $^{11}$C, with its published performance, would remove most of the exposure (Sec.~\ref{sec:cosmo}). A template fit that uses the spectral shape within the intervals does not change this (Appendix~\ref{app:template}): it reduces $\sigma$ by a factor of 1.3--1.9 at 10~t$\cdot$yr, but the $\fbp$ limit at $\fg = 10^{-5}$ moves only from 0.16 to 0.17, and reaching 0.006 without positron identification takes several hundred t$\cdot$yr.

This conclusion depends on the shape uncertainty of the untagged IBD prompt events, 10\% per interval in the reference. At 10~t$\cdot$yr and $\fg = 10^{-5}$ the $\fbp$ limit depends mainly on the product of $1-\varepsilon_n$ and this uncertainty: for $(\varepsilon_n$, uncertainty$)$ from $(0.5, 10\%)$ to $(0.99, 10\%)$ it ranges from 0.09 to 0.35, with 0.16 in the reference. At the same exposure the $\fg$ limit at $\fbp = 0.1$ tightens by about 40\% for $\varepsilon_n = 0.8$, while at $\fbp = 0.01$ it changes by less than 1\%. For $\fg \to 0$ and $^{11}$C at the lower end of the site-scaled range (0.20 times the reference rate, see below), reaching 0.006 without positron identification requires this uncertainty to be below 0.47\% for a hydrogen target or 1.35\% for a Gd target, and, even with no shape uncertainty, 12--16~t$\cdot$yr. For both targets this means predicting the number of untagged prompt events in each interval to $(4$--$5)\times10^{-4}$ of the IBD rate. Because untagged events gather at the edge of the detector (Sec.~\ref{sec:ibd}), the prediction relies on detector simulation, including the capture $\gamma$ cascade for a Gd target. Even large experiments determine the fraction of neutrons leaving the target from simulation rather than data [Sec.~5.3 of Ref.~\cite{DC:2014}]. With a 10\% shape uncertainty, 0.006 is out of reach for either target at any $^{11}$C rate down to 0.20 times. In a real detector $\fg$ and $\fbp$ come from the same topological ability and will be strongly correlated; their correlation is discussed in Sec.~\ref{sec:disc}.

\begin{figure}[t]
\includegraphics[width=\columnwidth]{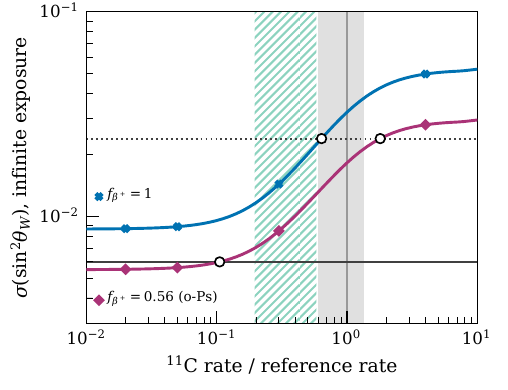}
\caption{$\sigma(\swsq)$ at infinite exposure at 25~\mwe\ versus the $^{11}$C (and $^{10}$C) rate in units of the reference rate of Sec.~\ref{sec:cosmo}, at $\fg = 10^{-6}$, for $\fbp = 1$ (crosses) and 0.56 (diamonds). Gray band: range of the reference estimate (0.60--1.35). Hatched band: the same scaling with the muon flux measured at the site (0.20--0.58). Horizontal lines: 0.006 (solid) and 0.024 (dotted). Open circles: rates at which $\sigma$ reaches 0.006 (solid line) or 0.024 (dotted line).}
\label{fig:c11}
\end{figure}

Figure~\ref{fig:c11} shows $\sigma$ at infinite exposure versus the $^{11}$C rate in units of the reference rate of Sec.~\ref{sec:cosmo}, 7.8~kg$^{-1}$\,day$^{-1}$, at $\fg = 10^{-6}$. With positron identification at the o-Ps level, 0.006 requires the $^{11}$C rate to be at most about 0.11 times the reference. Neither the range of the reference estimate (0.60--1.35) nor the same scaling done with the muon flux measured at the site instead of the 25~\mwe\ flux of Conrad \emph{et al.}, 0.20--0.58 times (Appendix~\ref{app:cosmo}), meets this. The conclusion that 0.006 needs positron identification beyond o-Ps tagging therefore holds even if the $^{11}$C rate is wrong by several times. For the comparison target of 0.024 the situation is different. o-Ps-level identification reaches it up to 1.8 times the reference $^{11}$C rate, and without positron identification it is reached at large exposure if the $^{11}$C rate is below 0.64 times. The site-scaled range satisfies this, so whether 0.024 needs positron identification depends on the $^{11}$C rate, for a hydrogen target.

Since $b_\gamma$ is the same at both depths (Sec.~\ref{sec:gamma}), the difference between 25 and 300~\mwe\ comes only from cosmogenic nuclides, and the positron emitters change the requirements most. At 300~\mwe\ $^{11}$C falls by a factor of about 62, and at 10~t$\cdot$yr and $\fg = 10^{-5}$ the $\fbp$ limit relaxes from 0.16 to 0.62, within reach of o-Ps tagging, while the $\fg$ limit with strong positron identification ($\fbp = 0.01$) hardly changes (Table~\ref{tab:limits}). The $\beta^-$ emitters are about 37 times more abundant at 25~\mwe\ and are not reduced by particle identification, but they are not a barrier: 0.006 is reached at 0.07~t$\cdot$yr for $(\fg, \fbp) = (10^{-6}, 10^{-3})$, and at 0.1~t$\cdot$yr with the $\beta^-$ rate doubled.

%% file: sections/discussion.tex
\section{Discussion}
\label{sec:disc}

\subsection{Particle identification}
\label{sec:disc_pid}

We compare published performance with the requirements at the electron efficiency of the LiquidO simulation, $\varepsilon_e = 0.87$ [Fig.~2(c) of Ref.~\cite{LiquidO:2021}], which makes the requirements slightly stricter than those of Table~\ref{tab:limits}. At 25~\mwe\ the main target 0.006 then requires $\fg \lesssim 4.2\times10^{-4}$ at 10~t$\cdot$yr with $\fbp = 0.01$, and $\fg \lesssim 1.7\times10^{-4}$ at 1~t$\cdot$yr with the same $\fbp$ or $1.4\times10^{-4}$ at 10~t$\cdot$yr with $\fbp = 0.1$. The simulated misidentification of 2~MeV $\gamma$ rays at this efficiency, read from Fig.~2(c), is $1.0\times10^{-2}$ for fibers along one axis with a scattering length of 5~mm, $9.8\times10^{-4}$ for one axis with 1~mm, and $3.1\times10^{-4}$ for two orthogonal axes with 1~mm, all with 3\% photodetection efficiency, a 1~cm fiber pitch, and a simple reconstruction without timing information; 100\% photodetection efficiency would give $8.4\times10^{-5}$. Only the two-axis configuration is compatible with the $\gamma$ condition for 0.006, and then only at 10~t$\cdot$yr and if the same selection passes $\fbp \lesssim 0.041$, which that study does not give. For 0.024 both 1~mm configurations suffice, whereas the 5~mm configuration, the default of the LiquidO paper, suffices only where the 3--8~MeV interval alone reaches the target.

The LiquidO values are for a single $\gamma$ energy of 2~MeV, and their dependence on energy over 1--3~MeV is not known. Our requirements, in turn, are stated for the singles of a tonne-scale detector per unit fiducial mass (Sec.~\ref{sec:gamma}). For other shielding or detector sizes the top axis of Fig.~\ref{fig:map} applies: with strong positron identification the requirement is a residual $\gamma$ rate of 0.4--0.9~kg$^{-1}$\,day$^{-1}$\,MeV$^{-1}$ at 1--2~MeV. A larger detector lowers $b_\gamma$ per unit mass by self-shielding, but in the limited space near a commercial reactor this may cost baseline or overburden. Within these conditions, the $\gamma$ requirement lies at the edge of what published simulations reach.

Two kinds of technique can lower $\fg$. Topological identification, with fiber read-out of an opaque scintillator or with a segmented detector, separates the several Compton-scattering sites of a $\gamma$ ray from the single deposit of an electron. The PROSPECT experiment, with a segmented detector at a research reactor, already uses the energy that annihilation $\gamma$ rays leave in neighboring segments, but to select IBD events~\cite{PROSPECT:2019}; for a single-electron selection in such a detector, no $\gamma$ or positron misidentification has been published. Separation of Cherenkov and scintillation light (slow liquid scintillator, water-based liquid scintillator) can add direction and particle type, but we found no quantitative e/$\gamma$ misidentification at MeV energies.

For positrons, timing offers tagging by o-Ps formation. In ordinary liquid scintillator o-Ps forms for $44 \pm 12\,(\text{sys}) \pm 5\,(\text{stat})\%$ of positrons~\cite{DCoPs:2014}, so even with full tagging efficiency $\fbp \ge 0.56$ (0.43--0.69 within the uncertainty of the formation fraction), short of the $\fbp \lesssim 0.16$ needed for 0.006 (Sec.~\ref{sec:res_map}). Pulse-shape methods that combine the o-Ps delay with the time spread from the annihilation $\gamma$ rays have been studied for a 20~kt detector. A JUNO simulation that takes electrons as signal and positrons as background passes about 30\% of positrons at 90\% electron efficiency for 2.75--3.25~MeV and no fewer than 5\% even at 50\% efficiency, so the separation is statistical rather than event by event [Sec.~4.2 and Figs.~12--13 of Ref.~\cite{Rebber:2021}]. In our model the positron condition at $\fg = 10^{-5}$ and 10~t$\cdot$yr is $\fbp \lesssim 0.14$ at $\varepsilon_e = 0.9$ and 0.075 at 0.5, so taken at face value the low-efficiency end would meet it; the study, however, is for 2.75--3.25~MeV in a 20~kt detector, whereas $^{11}$C positrons lie at 1--2~MeV. For topological identification the expectation of positron rejection is qualitative: a positron is followed by two 511~keV $\gamma$ rays, and energy that either of them deposits away from the primary deposit fails a single-cluster selection. No study gives $\fbp$ together with $\fg$ for one electron selection in a detector of the size considered here.

$\fg$ and $\fbp$ follow from the same electron selection. Tightening the selection lowers both together with $\varepsilon_e$, so a real detector lies not at a point of the $(\fg, \fbp)$ plane but on a curve parametrized by the selection criterion. Figure~\ref{fig:map}, with independent axes, is the reference for such a curve: the detector meets the target if its curve enters the allowed region. The shape of the curve, the relation between $\fg$ and $\fbp$ at the same $\varepsilon_e$, has not been quantified for any technique. Both probabilities also depend on energy, whereas we take one $\fg$ for 1--3~MeV and one $\fbp$ for all intervals. The interval that decides the result (Sec.~\ref{sec:res_map}) shows where a measured value matters most: 1--2~MeV when $\fg$ is near its limit, and 2--3~MeV with strong identification. The two positron backgrounds sit at different energies: $^{11}$C positrons, with kinetic energies below 0.96~MeV, fall in 1--2~MeV together with their annihilation $\gamma$ rays, whereas the untagged IBD prompt events that cover 3--8~MeV carry positrons of several MeV.

The survival probabilities can be calibrated with samples recorded in situ. Besides the tagged IBD prompt events, a positron sample over 1--8~MeV for $\fbp$ (Sec.~\ref{sec:ibd}), reactor-off singles and $\gamma$-ray sources give $\fg$, and $^{12}$B ($\beta^-$) in a short window after muons gives $\varepsilon_e$, mostly above 3~MeV; in 1--3~MeV, where $\varepsilon_e$ must be known to 0.9\% (Sec.~\ref{sec:res_exposure}), $^6$He is the main cosmogenic $\beta^-$ sample (Table~\ref{tab:cosmo}), but before selection it is about $10^{-5}$ of the singles at 1--2~MeV, so $\varepsilon_e$ there may have to rely on sources and simulation. The large IBD rate at 24~m from the core and the large cosmogenic rates at shallow depth are backgrounds and calibration samples at the same time. Tagged IBD prompt events in 1--2~MeV carry positrons with the kinetic energies of $^{11}$C decays, so they calibrate $\fbp$ where $^{11}$C lies. If positrons can be selected topologically, the prompt spectra of events with and without a neutron tag can be compared directly. This constrains in situ the shape uncertainty of untagged IBD events, on which the conclusion of Sec.~\ref{sec:res_pid} depends; the fiducial cut of Sec.~\ref{sec:ibd} reduces the untagged fraction itself.

Earlier projections expressed the effect of topological identification as an effective depth. For CLOUD, about 35~m from a reactor core under about 3~\mwe~\cite{CLOUD:2025}, Ref.~\cite{Delgadillo:2026} assumes that LiquidO reduces the backgrounds to the level of 300~\mwe, and Ref.~\cite{Brdar:2024} takes 300~\mwe\ as the most optimistic of three effective-overburden scenarios. Identification lowers $\gamma$ rays and positrons but not $\beta^-$ emitters, whereas depth lowers $\beta^-$ and $\beta^+$ emitters together, so an effective depth does not fix a point in Fig.~\ref{fig:map}. For $^{11}$C alone, the positron identification that makes 25~\mwe\ equivalent to 300~\mwe\ is $\fbp \approx 1/62 \approx 0.016$, while with strong positron identification the $\fg$ requirement hardly depends on depth (Table~\ref{tab:limits}). An ``effective 300~\mwe'' therefore stands for a detector that meets both conditions.

\subsection{Reactor-on/off subtraction}
\label{sec:disc_onoff}

The background-stability values assumed in earlier projections, converted with the rule of Appendix~\ref{app:syst}, lie near the demonstrated hardware level: apart from the optimistic 0.2\% of Ref.~\cite{Delgadillo:2026}, they fall at the 0.4\% of TEXONO and overlap the 0.25--0.5\% needed near the $\fg$ limit (Fig.~\ref{fig:delta}). Wide intervals lose the shape information within them, which the template fit of Appendix~\ref{app:template} partly recovers, but they do not average away the reactor-on/off differences that move many bins together, such as radon ($^{214}$Bi) or gain changes. Since the assumed stability, in the most favorable reading given by Appendix~\ref{app:syst}, is close to what has been demonstrated, the larger demand of earlier projections on a detector lies in the background suppression that they fix at a single value.

Reducing $\delta$ below the demonstrated hardware level requires modeling the time-varying backgrounds by source. The muon rate (which follows air pressure and sets the cosmogenic rates, including that of $^{11}$C), radon, and natural-radioactivity $\gamma$ peaks (gain and energy scale) can serve as monitoring channels, and the region above 8~MeV, where the signal is negligible, can normalize the background in situ. Outages can also change the $\gamma$ environment itself through work in the containment building, which needs a bound at the site. In the NEON NaI(Tl) experiment, in the tendon gallery of a neighboring reactor, reactor-off data taken mostly in winter left the seasonal variation of $^{222}$Rn in the reactor-on/off difference; it was treated with a time-dependent background model, and the radon model gave the largest systematic uncertainty [Supplemental Material of Ref.~\cite{NEON:2025}].

Reactor-off data also cannot remove backgrounds that follow the reactor power, and IBD is the only such background in our model. At research reactors with little overburden the singles vary with conditions in the reactor hall and include $\gamma$ rays from neutron capture and $^{16}$N decays~\cite{STEREO:2018}; such components act like untagged IBD events. At the commercial-reactor tendon gallery considered here, the fast-neutron rate was the same with the reactor on and off~\cite{NEOSfn:2016}. A component that follows the reactor power and is not modeled must stay below 0.4--0.7\% of the signal rate at 1--2~MeV (0.67\%, 0.38\%, and 0.45\% for a component shaped like the change of the signal with $\swsq$, flat over 1--3~MeV, or following the low-energy $\gamma$ singles), if it is subtracted with a 100\% uncertainty and judged by the 10\% criterion of Table~\ref{tab:extra}, or below 0.1--0.3\% (0.32\%, 0.14\%, 0.18\%) if it is left as an uncorrected bias of at most one third of $\sigma$ at $(\fg, \fbp) = (10^{-5}, 0.01)$ and 10~t$\cdot$yr. A component shaped like the change of the signal with $\swsq$ cannot be separated by the on/off difference of the electron candidates themselves; bounding it needs control samples outside the electron selection, such as on/off comparisons of $\gamma$-ray and neutron rates.

\subsection{Other channels and detection methods}
\label{sec:disc_other}

Two other measurements do without topological identification. IBD separates its background by the delayed coincidence. Crystal detectors such as CsI(Tl) and NaI(Tl) contain no hydrogen or carbon and therefore have neither IBD nor $^{11}$C, but their $\gamma$ rejection relies on vetoes from neighboring crystals or a surrounding liquid scintillator rather than on topology within a crystal, so the measurement is confined above the strongest natural $\gamma$ line, where the residual $\gamma$ rate decides the result; TEXONO sets our reference $R_\gamma$ there. Hydrogen-free targets also avoid IBD; the CF$_4$ time projection chamber of MUNU in addition reconstructed electron tracks~\cite{MUNU:2005}. In an organic scintillator neither route is open, because before selection the IBD prompt events and the $\gamma$ singles exceed the signal by large factors (Sec.~\ref{sec:intro}), so topological identification becomes a condition for the measurement, even in 3--8~MeV ($Z$ in Sec.~\ref{sec:res_map}).

Gd loading has gains and costs. It raises $\varepsilon_n$ (0.97 in our variant), relaxes the shape knowledge needed without positron identification from 0.47\% to 1.35\% (Sec.~\ref{sec:res_pid}), takes the 2.2~MeV delayed $\gamma$ ray of hydrogen capture, 82 times the signal at 2--3~MeV before tagging, out of that interval, and reduces accidental tags because its delayed signal lies above natural radioactivity. On the other hand, the $\gamma$ cascade of about 8~MeV from Gd capture is only partly contained in a small detector and can spread into 3--8~MeV (this reactor-correlated tail is not included in our calculation), and the tagging-efficiency uncertainty of a small Gd detector (STEREO, $8.4\times10^{-3}$~\cite{STEREO:2020}) is twice the hydrogen value we take as reference. Which target is better depends on the detector size and on that uncertainty.

Direction is an axis separate from particle identification: recoil electrons point away from the reactor, so a directional selection reduces all isotropic backgrounds, including the $\beta^-$ emitters that identification leaves. For a 170~t water Cherenkov detector, Ref.~\cite{Kim:2026} determines the normalization of the scattering signal from the directional distribution alone, without recoil energy, to 1.08--1.49\% for complete IBD rejection, and scans the neutron-tagging requirement for the IBD background [Table~7 of Ref.~\cite{Kim:2026}]. Extracting $\swsq$ from such a normalization requires an independent flux normalization. We do not include direction among our parameters.

%% file: sections/conclusions.tex
\section{Conclusions}
\label{sec:concl}

For an organic scintillator detector 24~m from a commercial reactor core under about 20~\mwe, we have written the requirements of a $\nuebar$--$e$ measurement of $\swsq$ as conditions on the survival probabilities $\fg$ and $\fbp$ of an electron selection and on the background stability $\delta$ of the reactor-on/off subtraction.

At the levels assumed here, exposure, background stability, and flux normalization do not prevent reaching 0.006. Beyond about 10~t$\cdot$yr the uncertainty is set by systematic terms, so detector performance, not exposure, decides whether 0.006 is reached. When $\fg$ is at its limit the subtraction needs the 0.4\% hardware stability shown by TEXONO, now for the whole reactor-on/off difference including environmental components, and better identification relaxes this; the background uncertainties assumed in earlier projections, converted to our intervals, lie at the same level, apart from the optimistic 0.2\% of Ref.~\cite{Delgadillo:2026}. At the exposures considered here, normalization by the IBD events recorded in the same target is a precondition: with the flux model alone 0.006 is not reached at 10~t$\cdot$yr. For the requirements below to keep their values within 10\%, the neutron-tagging efficiency has to be known to about 0.5\%, and the energy scale, the electron efficiency of the selection, and the purity of the tagged IBD sample to better than 1\% each, or to about 0.5\% together. Electron-like events among the singles, which particle identification does not reduce, must by the same criterion stay below about 0.03~kg$^{-1}$\,day$^{-1}$\,MeV$^{-1}$ at 1--3~MeV.

The main target of 0.006 requires two things of the electron selection. With strong positron identification it may pass at most $(2$--$5)\times10^{-4}$ of $\gamma$ events, which leaves 0.4--0.9~kg$^{-1}$\,day$^{-1}$\,MeV$^{-1}$ of $\gamma$ rays at 1--2~MeV, and even with $\gamma$ rays removed it may pass at most 11--17\% of positrons (1~t$\cdot$yr to infinite exposure), or about 30\% with the cosmogenic rates scaled to the muon flux measured at the site. The second condition rules out ortho-positronium tagging in ordinary liquid scintillator, which at full tagging efficiency gives $\fbp \approx 0.56$, at the reference cosmogenic rates. Two inputs bear on this. The $^{11}$C rate at shallow depth has not been measured, but positron identification remains necessary down to 0.20 times our reference rate, the lower end of the scaling with the muon flux measured at the site. The 10\% shape uncertainty assigned to untagged IBD prompt events weighs more: positron identification could be dispensed with only if these events are predicted in each interval to $(4$--$5)\times10^{-4}$ of the IBD rate.

The comparison target of 0.024, the level of recent projections, needs $\fg$ of a few times $10^{-3}$ with $\fbp = 0.1$, or positron identification at the o-Ps level when $\fg$ is small. For a hydrogen target, whether it needs positron identification at all depends on the $^{11}$C rate: without it, 0.024 is reached at large exposure below 0.64 times the reference rate, which the site-scaled range satisfies. An effective overburden of 300~\mwe, used in earlier projections to stand for topological identification, corresponds for $^{11}$C to $\fbp \approx 0.016$ and leaves the $\fg$ requirement almost unchanged, so it stands for a detector that meets both conditions.

Of published performance, only the two-axis LiquidO configuration, $3.1\times10^{-4}$ at 87\% electron efficiency for 2~MeV $\gamma$ rays, is compatible with the $\gamma$ condition of the main target, and only at 10~t$\cdot$yr if the same selection passes $\fbp \lesssim 0.041$. The published positron misidentification from pulse shape, about 30\% at 90\% electron efficiency, was obtained near 3~MeV for a 20~kt detector, whereas $^{11}$C lies at 1--2~MeV, and no study gives $\fbp$ together with $\fg$ for one selection. The requirements thus lie beyond any demonstrated detector, and published simulations reach only the $\gamma$ requirement, at their edge.

Under these assumptions, the measurement is decided by event-topology identification at MeV energies, which IBD detectors use as an aid to the delayed coincidence but which $\nuebar$--$e$ scattering in an organic scintillator needs as a condition. The requirements derived here give such detectors a quantitative target: $\fg$ and $\fbp$ determined from the same electron selection and as functions of energy, which no published study yet provides. Stated as a residual rate, the $\gamma$ requirement also applies to other shielding and detector sizes.

%% file: sections/appendix.tex
\section{Systematic terms and earlier background uncertainties}
\label{app:syst}

Table~\ref{tab:syst} collects the covariance terms of Sec.~\ref{sec:cov}. Each enters as a fraction of the expected count in an interval, evaluated at the Asimov point. Table~\ref{tab:intervals} gives the contribution of each interval; Secs.~\ref{sec:res_map} and \ref{sec:res_exposure} discuss them. Table~\ref{tab:extra} gives the limits on calibration terms that are not in the reference covariance (Sec.~\ref{sec:res_exposure}).

\begin{table*}[t]
\caption{Covariance terms, defined in Sec.~\ref{sec:cov}. Three values are for 1--2, 2--3, and 3--8~MeV, and the subscripts 1, 2, 3 of $\rho$ follow the same order. The residual $\gamma$ rate $R_\gamma$ in 3--8~MeV is part of the background and enters through the counting and $\delta$ terms.}
\label{tab:syst}
\begin{ruledtabular}
\begin{tabular}{llll}
Term & Size & Correlation between intervals & Source \\
\hline
Counting statistics & Poisson; tagged sample $1/\sqrt{N_{\rm tag}}$ & none (tagged sample: full) & Sec.~\ref{sec:stat} \\
Background stability $\delta$ & 0.4\% & $\rho_\delta = 0$, 0.5, 1 (worst kept) & \cite{TEXONO:2010} (Table~V) \\
Tagging efficiency $\delta\varepsilon_n$ & 0.4\% (absolute) & full & Sec.~\ref{sec:ibd} \\
Untagged IBD prompt shape & 10\% & none & Sec.~\ref{sec:ibd} \\
IBD normalization & 0.81\% & full & \cite{Conrad:2005} (p.~9, Table~VIII) \\
Flux below the IBD threshold & 6\% & full & \cite{Kopeikin:2004} (p.~4) \\
Shape residual & 0.79, 0.20, 0.42\% & $\rho_{12} = -0.94$, $\rho_{23} = 0.83$, $\rho_{13} = -0.92$ & \cite{DayaBay:2021} \\
Flux model (no normalization) & 4.1, 4.3, 5.2\% & full & \cite{Huber:2011,Mueller:2011} \\
\end{tabular}
\end{ruledtabular}
\end{table*}

\begin{table*}[t]
\caption{Contribution of each interval: $\sigma(\swsq)$ for the three intervals combined and with one interval removed, in units of $10^{-3}$, and the significance $Z_i$ of the signal in each interval (Sec.~\ref{sec:floor}). $\infty$ denotes infinite exposure, where $Z_i$ no longer depends on exposure. $\delta = 0.4\%$, $\varepsilon_e = 1$.}
\label{tab:intervals}
\begin{ruledtabular}
\begin{tabular}{ccc cccc ccc}
Depth & Exposure & $(\fg, \fbp)$ & $\sigma$ & $\sigma$ without & $\sigma$ without & $\sigma$ without & $Z$ & $Z$ & $Z$ \\
 & (t$\cdot$yr) & & & 1--2 & 2--3 & 3--8 & (1--2) & (2--3) & (3--8) \\
\hline
25~\mwe & 10 & $(10^{-5}, 0.01)$ & 2.19 & 2.35 & 2.95 & 2.21 & 224 & 128 & 7.6 \\
 & 10 & $(10^{-5}, 0.1)$ & 4.31 & 5.80 & 5.41 & 4.46 & 49.4 & 35.7 & 5.4 \\
 & 10 & $(10^{-4}, 0.1)$ & 5.02 & 6.63 & 6.12 & 5.38 & 42.0 & 30.4 & 5.4 \\
 & 10 & $(4\times10^{-4}, 0.01)$ & 5.26 & 9.57 & 5.39 & 5.32 & 49.1 & 19.7 & 7.6 \\
 & 10 & $(10^{-5}, 0.56)$ & 18.6 & 28.3 & 23.0 & 18.7 & 10.0 & 6.7 & 1.3 \\
 & 10 & $(10^{-5}, 1)$ & 32.6 & 50.1 & 40.1 & 32.7 & 5.7 & 3.7 & 0.76 \\
 & $\infty$ & $(10^{-5}, 0.01)$ & 1.95 & 1.98 & 2.84 & 1.96 & 380 & 262 & 8.7 \\
 & $\infty$ & $(10^{-5}, 0.1)$ & 4.11 & 5.62 & 5.02 & 4.26 & 55.1 & 37.1 & 5.8 \\
 & $\infty$ & $(10^{-4}, 0.1)$ & 4.67 & 6.07 & 5.68 & 5.10 & 46.1 & 33.7 & 5.8 \\
 & $\infty$ & $(4\times10^{-4}, 0.01)$ & 4.82 & 8.33 & 4.93 & 4.96 & 54.8 & 22.9 & 8.7 \\
 & $\infty$ & $(10^{-5}, 0.56)$ & 18.4 & 28.2 & 22.5 & 18.5 & 10.3 & 6.7 & 1.4 \\
 & $\infty$ & $(10^{-5}, 1)$ & 32.4 & 50.0 & 39.7 & 32.4 & 5.8 & 3.7 & 0.76 \\
300~\mwe & 10 & $(10^{-5}, 0.1)$ & 2.95 & 5.66 & 3.02 & 2.96 & 242 & 36.8 & 5.8 \\
 & 10 & $(4\times10^{-4}, 0.01)$ & 4.89 & 9.19 & 4.99 & 4.92 & 55.0 & 20.4 & 8.7 \\
\end{tabular}
\end{ruledtabular}
\end{table*}

\begin{table*}[t]
\caption{Calibration terms not in the reference covariance, and the neutron-tagging efficiency varied from its reference value, at 25~m.w.e. Each limit is for that term alone. Limit (i): value at which $\fg$ at $\fbp = 0.1$ in Table~\ref{tab:limits} at 10~t$\cdot$yr, the entry that moves most for every term, shrinks by 10\%. Limit (ii): value at which $\sigma$ at infinite exposure for $(\fg, \fbp) = (10^{-6}, 10^{-3})$ reaches 0.006. Last column: that $\sigma$ for the value in parentheses; the reference value is 0.0018. $b_{\rm res}$ is in kg$^{-1}$\,day$^{-1}$\,MeV$^{-1}$. The energy-scale term is separate from the 0.5\% in the IBD normalization (Table~\ref{tab:syst}), which concerns the tagged sample.}
\label{tab:extra}
\begin{ruledtabular}
\begin{tabular}{llccc}
Term & Enters & Limit (i) & Limit (ii) & Floor $\sigma_\infty$ \\
\hline
Energy scale & interval edges, signal and untagged prompt events & 0.88\% & none & 0.0032 (1\%) \\
Electron efficiency, per interval & signal & 0.93\% & 4.1\% & 0.0024 (1\%) \\
Electron efficiency, common & signal & 0.72\% & 3.7\% & 0.0026 (1\%) \\
Purity of the tagged sample & normalization and untagged IBD events & 0.68\% & 3.4\% & 0.0026 (1\%) \\
Neutron-tagging efficiency $\delta\varepsilon_n$ & as in Table~\ref{tab:syst} & 0.55\% & 2.9\% & 0.0026 (1\%) \\
Electron-like residual $b_{\rm res}$ & added to the 1--3~MeV background & 0.033 & 1.1 & 0.0019 (0.03) \\
Reclassification $\eta$ & $\fg \to (1-\eta)\fg + \eta\,\varepsilon_e$ in 1--3~MeV & $2.1\times10^{-5}$ & $5.7\times10^{-4}$ & 0.0024 ($10^{-4}$) \\
\end{tabular}
\end{ruledtabular}
\end{table*}

The background uncertainties of earlier projections are assigned per energy bin and are uncorrelated between bins [Sec.~IV~A of Ref.~\cite{Cao:2026}; Table~III of Ref.~\cite{Delgadillo:2026}]. For a relative uncertainty $\delta_b$ in each of the $N$ bins of an interval, with backgrounds $B_j$, the relative uncertainty of the interval background is
\begin{equation}
\delta_{\rm eff} = \delta_b \, \frac{\sqrt{\sum_j B_j^2}}{\sum_j B_j} \approx \frac{\delta_b}{\sqrt{N}} ,
\label{eq:deltaeff}
\end{equation}
where the approximation holds for equal $B_j$; a background that falls across the interval gives a larger value. Reference~\cite{Cao:2026} uses 0.1~MeV bins [Sec.~III~B] and assigns 1.0\% to radioactivity and 1.5\% to muon-induced backgrounds [Sec.~IV~A]. For a 1~MeV interval ($N = 10$) these become 0.32\% and 0.47\%, and for 3--8~MeV ($N = 50$) 0.14\% and 0.21\%. Its $\chi^2$ adds the two in quadrature and applies the sum to the total background of each bin [Eq.~(7)]; read this way, the value is 1.8\% per bin, or 0.57\% for a 1~MeV interval. Reference~\cite{Delgadillo:2026} assumes 1\% (conservative) or 0.2\% (optimistic) [Table~III], with bins of 0.1~MeV for its TAO configuration and 0.2~MeV for CLOUD [Table~II]. For a 1~MeV interval these become 0.063--0.32\% (TAO) and 0.089--0.45\% (CLOUD). The band in Fig.~\ref{fig:delta} shows the per-component values of Ref.~\cite{Cao:2026} for a 1~MeV interval, 0.32--0.47\%, and the dashed line the optimistic value of Ref.~\cite{Delgadillo:2026} for TAO, 0.063\%.

The conversion places the earlier values on the $\delta$ axis but does not make the quantities equal. $\delta$ is the uncertainty in transferring the reactor-off background to the reactor-on period and is fully correlated within an interval, so finer bins do not reduce it; the earlier values describe how well the background shape is known bin by bin.

\section{Cosmogenic nuclides}
\label{app:cosmo}

Table~\ref{tab:cosmo} gives the production rates of the $\beta$-decaying cosmogenic nuclides before any veto and the fraction of decays whose visible energy falls in each interval.

\begin{table*}[t]
\caption{Cosmogenic $\beta$ emitters: rates before veto, in t$^{-1}$\,day$^{-1}$, and fractions of decays in each interval. The TAO depth is defined by its measured muon flux and corresponds to about 40~m.w.e. $^9$Li and $^8$He are combined in the rates; the window fractions of $^8$He are 0.042, 0.097, and 0.748. The $^{11}$C ranges are described in the text.}
\label{tab:cosmo}
\begin{ruledtabular}
\begin{tabular}{cc cccc c}
Nuclide & Decay & 25~\mwe & TAO depth & 50~\mwe & 300~\mwe & Fraction in 1--2 / 2--3 / 3--8~MeV \\
\hline
$^{12}$B & $\beta^-$ & 150 & 77.7 & 60 & 4.0 & 0.034 / 0.063 / 0.596 \\
$^{8}$Li & $\beta^-$ & 10 & 5.55 & 4.4 & 0.28 & 0.035 / 0.066 / 0.622 \\
$^{9}$Li + $^{8}$He & $\beta^-$ & 5.3 & 2.91 & 2.3 & 0.15 & 0.055 / 0.077 / 0.620 ($^9$Li) \\
$^{6}$He & $\beta^-$ & 40 & 21.7 & 17 & 1.1 & 0.467 / 0.275 / 0.018 \\
$^{9}$C & $\beta^+$ & 12.1 & 6.6 & 5.2 & 0.34 & 0.024 / 0.055 / 0.454 \\
$^{8}$B & $\beta^+$ & 17.9 & 9.77 & 7.7 & 0.50 & 0.008 / 0.029 / 0.496 \\
$^{11}$C & $\beta^+$ & 7849 & 3402 & 2534 & 127 & 1 / 0 / 0 \\
 & & (4680--10557) & (2044--4574) & (1532--3406) & (83--170) & \\
$^{10}$C & $\beta^+$ & 150 & 64.8 & 48.3 & 2.42 & 0.081 / 0.762 / 0.157 \\
\hline
\multicolumn{2}{l}{Muon flux (m$^{-2}$\,s$^{-1}$)} & 88.3 & 35.3 & 24.6 & 0.53 & \\
\multicolumn{2}{l}{Mean muon energy $\bar E_\mu$ (GeV)} & 13.0 & 14.6 & 16.0 & 53.4 & \\
\end{tabular}
\end{ruledtabular}
\end{table*}

The rates of the $\beta^-$ emitters, $^9$C, and $^8$B are from Table~VII of Conrad \emph{et al.}~\cite{Conrad:2005}. For the TAO depth we interpolate that table log--log in muon flux, using the flux measured at TAO, 35.3~m$^{-2}$\,s$^{-1}$~\cite{TAO:2026}. The window fractions use ENSDF $\beta$ spectra and branchings~\cite{ENSDF}. The visible energy includes the $\beta$ particle, the $\gamma$ rays from bound levels of the daughter (4.44~MeV for $^{12}$B, 0.98~MeV for $^8$He, 0.72 and 1.74~MeV for $^{10}$C), and for $\beta^+$ emitters both annihilation $\gamma$ rays; $\alpha$ particles, neutrons, and tritons from break-up of the daughter are not included.

$^{11}$C is not in Table~VII of Conrad \emph{et al.} We scale the yields measured deep underground, $(866 \pm 153)\times10^{-7}~\mu^{-1}\,{\rm g}^{-1}\,{\rm cm}^2$ by KamLAND at a mean muon energy of 260~GeV [Table~V of Ref.~\cite{KamLAND:2010}] and $(886 \pm 115)\times10^{-7}~\mu^{-1}\,{\rm g}^{-1}\,{\rm cm}^2$ by Borexino at 283~GeV [Table~4 of Ref.~\cite{Borexino:2013}], each with a power law in the mean muon energy, take their weighted mean, and multiply by the muon flux:
\begin{equation}
R(^{11}{\rm C}) = \Big\langle Y_k \left( \bar E_\mu / \bar E_k \right)^{\alpha} \Big\rangle_w \, \Phi_\mu .
\label{eq:c11}
\end{equation}
The reference uses $\alpha = 0.703$ from KamLAND's FLUKA calculation [Table~IV of Ref.~\cite{KamLAND:2010}], $\bar E_\mu = 13$~GeV at 25~\mwe, and the flux of Conrad \emph{et al.}; at other depths $\bar E_\mu$ is interpolated from Table~I of Wang \emph{et al.}~\cite{Wang:2001}. The range varies $\bar E_\mu$ over 10--17~GeV at 25~\mwe, which covers the values quoted for shallow sites~\cite{Wang:2001,PaloVerde:2000}, $\alpha$ over 0.70--0.77, the upper value being the exponent fitted to neutron yields by Daya Bay~\cite{DayaBayN:2018}, and the yields by $\pm1\sigma$. As a cross-check, the neutron yield measured by Palo Verde at 32~\mwe\ [Eq.~(11) of Ref.~\cite{PaloVerde:2000}], multiplied by the $^{11}$C-to-neutron ratio measured deep underground (0.29--0.31)~\cite{Borexino:2013} scaled to the shallow muon energy, gives 1.3 times our reference rate.

The scaling omits three corrections: the flux of Conrad \emph{et al.} is not converted to muon track length per unit volume, the power law is applied to the mean muon energy rather than averaged over the energy spectrum, and the carbon density of the target is not matched to those of KamLAND and Borexino. No $^{11}$C rate measured at a depth of tens of m.w.e. has been published.

The muon flux at the site, one sixth of the sea-level flux~\cite{NEOS:2017,NEON:2023} or about 28~m$^{-2}$\,s$^{-1}$, lies between the TAO-depth and 50~\mwe\ columns. The $^{11}$C ranges of these two columns together, 1532--4574~t$^{-1}$\,day$^{-1}$, are 0.20--0.58 times the reference rate; this is the site range in Fig.~\ref{fig:c11}.

A threefold-coincidence (TFC) veto removes, for a time $T$ after a muon followed by a neutron capture, a region around the capture point and the muon track. Borexino (a 1.2~m sphere, a 0.7~m cylinder, $T = 2.5$~h) tags 90.2\% of $^{11}$C and keeps 63.3\% of the exposure [Sec.~3.1 and Table~2 of Ref.~\cite{BorexinoTFC:2021}]. Its geometric efficiency, with the effect of the finite $T$ removed, is $e_{\rm geo} = 0.9075$, and the surviving fraction is $f_C = 1 - e_{\rm geo}(1 - e^{-T/\tau})$ with $\tau = 29.4$~min, so $f_C \ge 0.09$ and $f_C = 0.3$ needs $T = 43$~min.

Counting each neutron produced at the rate of Conrad \emph{et al.} [Table~VII of Ref.~\cite{Conrad:2005}] as a trigger, which overestimates the trigger rate $R$, and vetoing only the sphere, a fraction $\phi$ of the detector volume, leaves an exposure $\exp(-R T \phi)$. At 25~\mwe\ none survives with a 1.2~m radius; with 10~cm and the Borexino $e_{\rm geo}$, 24--32\% survives for $f_C = 0.3$ and 1--2\% for $f_C = 0.1$ (density 0.8--1.0~t\,m$^{-3}$), and keeping half would need 8~cm or less. At 300~\mwe\ half survives at 27~cm ($f_C = 0.3$) or 19~cm ($f_C = 0.1$). At either depth, whether TFC tags $^{11}$C efficiently within such small radii has not been published.

\section{Template fit}
\label{app:template}

The counting analysis does not use the spectral shape within an interval. To test whether the need for positron identification comes from this, we fit the same signal and background model in 52 bins of 0.25~MeV from 1 to 14~MeV, with the reactor-on and reactor-off spectra fitted together in the Gaussian approximation. The bins above 8~MeV contain almost no signal and constrain the backgrounds. The fit has the following parameters besides $\swsq$:
\begin{itemize}
\item the rates of the nine cosmogenic nuclides, common to reactor-on and reactor-off data, each constrained by the relative uncertainty of the KamLAND yield [Table~V of Ref.~\cite{KamLAND:2010}]; $^6$He, not measured there, is free;
\item an energy-scale and a linear-tilt distortion common to all cosmogenic templates, each with a 10\% prior;
\item the residual $\gamma$ rate in each 0.25~MeV bin, free, so that no $\gamma$ shape is assumed;
\item in each of the regions 1--2, 2--3, 3--8, and 8--14~MeV: $\delta$ as in the counting analysis, a free linear slope of $\delta$, and a free linear slope of the untagged IBD prompt spectrum; the slopes are centred so that they leave the region sums unchanged;
\item the neutron-tagging efficiency, untagged IBD shape, and signal-prediction terms of Table~\ref{tab:syst}.
\end{itemize}

Because the slopes leave the region sums unchanged, the fit contains the counting analysis, and its $\sigma$ is never larger. At six points where the counting analysis misses 0.006, with positron identification at the o-Ps level ($\fbp = 0.56$) or none and $\fg$ from $10^{-5}$ to $10^{-2}$, the gain, the ratio of $\sigma$ from the counting analysis to that from the template fit, is 1.06--1.16 at 1~t$\cdot$yr and 1.31--1.86 at 10~t$\cdot$yr.

The gain grows with exposure because the template fit separates the reactor-on/off background difference from the signal by its shape, which the counting analysis cannot do; at 1~t$\cdot$yr counting statistics dominate. The gain is largest at $\fg = 10^{-2}$, where $\delta$ dominates. It changes the requirements little. At 10~t$\cdot$yr the largest $\fbp$ that allows 0.006 is 0.17, 0.15, and 0.056 for $\fg = 10^{-5}$, $10^{-4}$, and $4\times10^{-4}$, against 0.16, 0.13, and 0.035 for counting; at 1~t$\cdot$yr it is 0.11 and 0.059 against 0.11 and 0.053, and 0.006 is out of reach at $4\times10^{-4}$ in both. Without positron identification ($\fbp = 1$), counting does not reach 0.006 at any exposure up to $10^4$~t$\cdot$yr, and the template fit reaches it at 300, 450, and 570~t$\cdot$yr for the same three values of $\fg$.

These results depend on how well the shapes within a region are known. If the slopes are constrained instead of free, the slope of $\delta$ to 0.4\% and that of the untagged IBD prompt spectrum to 10\% at the region edges, the $\fbp$ limits at 10~t$\cdot$yr become 0.26, 0.23, and 0.11, and $\fbp = 1$ reaches 0.006 at 170--360~t$\cdot$yr. For a template fit to replace positron identification, the shape of the reactor-on/off background difference and of the untagged IBD prompt spectrum within each region must therefore be known, and the precision of that knowledge becomes a requirement of its own. A resolution of $5\%/\sqrt{E}$ changes the $\fbp$ limits by less than 1\% but raises the exposure needed without positron identification to 480--620~t$\cdot$yr, because the cosmogenic $\beta$ spectra are then less well separated.